\documentclass[aps,prd,reprint,onecolumn,notitlepage,amsmath,amssymb,nofootinbib,longbibliography]{revtex4-2}
\usepackage{graphicx}
\usepackage{booktabs}
\usepackage{multirow}
\usepackage[colorlinks=true,linkcolor=blue,citecolor=blue,urlcolor=blue]{hyperref}
\usepackage{orcidlink}
\hypersetup{
  pdftitle={Prior Dependence of Phantom-Divide Crossing in Density-Fraction Dark Energy: A Bayesian Comparison with CPL},
  pdfauthor={Vishal M C, Debottam Nandi, and Sankarsan Tarai},
  pdfsubject={Late-time expansion and density-fraction dark energy}
}

\begin{document}
\title{Prior Dependence of Phantom-Divide Crossing in Density-Fraction Dark Energy: A Bayesian Comparison with CPL}
\author{Vishal M C \,\orcidlink{0009-0006-4657-0756}}
\email{vishal.mc2023@vitstudent.ac.in}
\affiliation{Department of Physics, School of Advanced Sciences, Vellore Institute of Technology (VIT) Chennai, Chennai 600127, India}
\author{Debottam Nandi \,\orcidlink{0000-0002-7719-9623}}
\email{debottam.nandi@vit.ac.in}
\affiliation{Department of Physics, School of Advanced Sciences, Vellore Institute of Technology (VIT) Chennai, Chennai 600127, India}
\author{Sankarsan Tarai \,\orcidlink{0000-0001-7209-4710}}
\email{sankarsan.tarai@vit.ac.in}
\affiliation{Department of Mathematics, School of Advanced Sciences, Vellore Institute of Technology (VIT) Chennai, Chennai 600127, India}

\begin{abstract}
We investigate the observational distinguishability of a density-fraction dark-energy parametrization from the Chevallier--Polarski--Linder (CPL) model and the prior dependence of its phantom-divide crossing. We constrain the model using cosmic chronometer (CC), DESI DR2 baryon acoustic oscillation (BAO), and Union3.1 supernova data, treating the sound horizon as a free parameter and excluding a cosmic microwave background likelihood. We compare it with $\Lambda$CDM, $w$CDM, and CPL using information criteria and Bayesian evidence. Although the density-fraction and CPL models yield nearly identical minimum $\chi^2$ values, their equation-of-state histories can differ at finite redshift; these differences are strongly suppressed in expansion-rate and distance predictions. For 384 posterior histories, the median covariance-weighted squared separation from locally matched CPL is $3.4$, falling to $0.014$ after refitting $(w_0,w_a)$ and to $0.004$ after additionally refitting $(H_0,\Omega_{m0},r_d)$, with a 95th percentile of $0.08$. This indicates limited distinguishability using background observables. Over $0<z_c\leq 2.33$, $82.8\%$ of Union3.1 posterior histories cross $w=-1$, compared with $56\%$ of prior histories (odds ratio $K\simeq 3.7$), a weak update rather than a detection. The result is inconclusive for Pantheon+ and sensitive to the endpoint prior. Requiring $|1+w|>0.05$ on both sides of $-1$ gives $\ln K\simeq 1.0$ for Union3.1 and $-0.1$ for Pantheon+. Bayesian evidence shows no decisive preference over $\Lambda$CDM, while preference over CPL is weak and prior-dependent. Thus, the parametrization provides a viable description of late-time expansion, but current background data have limited power to distinguish it from CPL.
\end{abstract}

\maketitle

\section{Introduction}\label{sec:intro}

The late-time expansion of the Universe is accelerating
\cite{SupernovaSearchTeam:1998fmf,SupernovaCosmologyProject:1998vns,Peebles:2002gy,Padmanabhan:2002ji,Copeland:2006wr,Frieman:2008sn,Turner:1997npq,Efstathiou:1999tm}. A cosmological
constant provides a simple description of this accelerated
expansion, with an equation-of-state parameter fixed at
$w=-1$. However, the physical origin of its small energy
density remains unresolved
\cite{weinberg1989cosmological,Carroll:2000fy}. Recent
baryon acoustic oscillation (BAO) measurements from the Dark
Energy Spectroscopic Instrument (DESI) have renewed interest
in the possibility of a time-dependent dark-energy equation
of state, particularly when combined with cosmic microwave
background (CMB) and supernova observations
\cite{DESI:2024mwx,DESI:2025zgx,DESI:2025fii,Efstathiou:2024xcq,Giare:2024gpk,Cortes:2024lgw,DESI:2024aqx}.
The inferred evolution, however, depends on the adopted
supernova compilation \cite{Brout:2022vxf,Scolnic:2021amr,DES:2024jxu,Rubin:2023jdq}, calibration, and dark-energy
parametrization. This motivates complementary investigations
of the late-time expansion using alternative phenomenological
descriptions.

Dynamical dark energy can arise in scalar-field theories
or more general effective descriptions
\cite{Wetterich:1987fm,Ratra:1987rm,Caldwell:1997ii,
Zlatev:1998tr,Tsujikawa:2013fta,Caldwell:2005tm,Clifton:2011jh}. For a canonical scalar
field \cite{Steinhardt:1999nw,Armendariz-Picon:2000nqq,Copeland:1997et,Scherrer:2007pu} with positive energy density,
$1+w=\dot\phi^2/\rho_\phi\geq0$. Consequently, a dark-energy
history that crosses below $w=-1$ \cite{Caldwell:2003vq,Carroll:2003st,Feng:2004ad,Ozulker:2025ehg} raises questions about
the underlying degrees of freedom and their perturbative
behaviour
\cite{Caldwell:1999ew,Vikman:2004dc,Hu:2004kh,Kunz:2006wc,Cai:2009zp}. The present work focuses exclusively on the
homogeneous cosmological background and does not address
the perturbative stability of the underlying theory.

A common phenomenological approach describes dark energy
through an explicit redshift dependence of its equation
of state, as in the Chevallier--Polarski--Linder (CPL)
parametrization
\cite{Chevallier:2000qy,Linder:2002et,Cooray:1999da,Sahni:1999gb,Sahni:2006pa,Linder:2006sv,Linder:2008pp,Albrecht:2006um,Bassett:2004wz,Wang:2004py,Zhao:2017cud,Holsclaw:2010sk,Seikel:2012uu,Hee:2015eba}. An alternative
approach uses the dark-energy density fraction as the
independent variable. Xie \emph{et al.} considered a
linear dependence on the dark-energy fraction and compared
it with CPL \cite{Lei:2013pea}, while Tarrant \emph{et al.}
investigated a polynomial expansion in the same fraction
\cite{Tarrant:2013xka}. In this work, we revisit the linear
density-fraction parametrization using the form
\begin{equation}
w(z)=-1+\epsilon\left[\Omega_c-\Omega_m(z)\right].
\label{eq:w_intro}
\end{equation}
Here, $\epsilon$ controls the dependence of the equation
of state on the matter density fraction, while $\Omega_c$
specifies the matter fraction at which the phantom divide
$w=-1$ is reached, provided that the cosmological trajectory
attains this value. For a spatially flat universe containing
pressureless matter and dark energy, this expression is
algebraically equivalent to a linear expansion in
$\Omega_{\rm DE}$. We refer to it as the
$\Omega_{\rm DE}$-based density-fraction parametrization.
Throughout this work, matter and dark energy are assumed
to be separately conserved, with no direct energy exchange
between the two components.

Different dark-energy parametrizations can produce
very similar cosmological distances, even when their
equation-of-state histories differ. This is because
the expansion rate depends on an integral of the
equation of state, while cosmological distances involve
a further integration over the expansion history
\cite{Maor:2000jy,Huterer:2000mj,Linder:2005ne,
Shlivko:2024llw,Wolf:2024eph}. This degeneracy has also
been discussed in the context of alternative
parametrizations, including the
Jassal--Bagla--Padmanabhan and Barboza--Alcaniz forms
\cite{Jassal:2004ej,Barboza:2008rh}. Motivated by this,
we address two related questions. First, to what extent
can the density-fraction parametrization be distinguished
from CPL when their equation-of-state histories are
matched at the present epoch in both value and first
derivative? In particular, we investigate whether the
differences between the reconstructed histories remain
observable after propagating them to the expansion rates
and cosmological distances. We quantify this using
noiseless predictions and the adopted observational
covariances, followed by an independent CPL refitting
procedure. Second, how sensitive is the inferred
phantom-divide crossing to the adopted prior prescription?
We investigate this by comparing crossing probabilities
under alternative prior choices while keeping the
observational likelihood fixed. Results from available
Pantheon+ analyses are also presented for comparison.
These investigations focus on the information contained
in late-time background observations, without imposing
a CMB likelihood or an early-Universe calibration of
the sound horizon.

We constrain the model using cosmic chronometer (CC)
measurements \cite{Jimenez:2001gg,Moresco:2022phi},
DESI DR2 BAO observations
\cite{DESI:2025zgx,DESI:2025zpo}, and the Union3.1
supernova compilation, based on the Union3/UNITY analysis
\cite{Rubin:2023jdq,Hoyt:2026fve,Rubin:2026qdt}. The sound horizon at the drag epoch
and the supernova magnitude offset are treated as free
nuisance parameters. No CMB likelihood or local
distance-ladder calibration is included in the baseline
analysis. We compare the resulting constraints and
background evolution with those of $\Lambda$CDM,
$w$CDM, and CPL using the Akaike and Bayesian information
criteria \cite{Akaike:1974vps}
and Bayesian evidence \cite{Trotta:2008qt}. Since the
baseline prior on $\Omega_c$ restricts the allowed
parameter space, the inferred crossing probabilities
are necessarily conditional on the adopted prior.
We therefore examine their sensitivity to alternative
prior prescriptions. In addition, we derive the
analytical crossing redshift, the associated extremum
of the dark-energy density, and a local mapping to
the CPL parametrization. These results provide
complementary tools for interpreting the observational
constraints without presupposing the detection of
a phantom-divide crossing.

The remainder of the paper is organized as follows.
Section~\ref{sec:theory} introduces the background model
and discusses its analytical properties.
Section~\ref{sec:data} describes the observational
datasets, parameter inference, and model-comparison
methodology. The phantom-crossing condition and its
analytical properties are discussed in
Sec.~\ref{subsec:crossing}. The cosmological diagnostics
are presented in Sec.~\ref{subsec:deceleration_parameter},
while the observable-level comparison with CPL is
discussed in Sec.~\ref{sec:cpl_distinguish}.
The reconstructed dark-energy history and crossing
statistics are presented in Sec.~\ref{sec:reconstruction}.
Finally, Sec.~\ref{sec:conclusion} summarizes our
main findings.

\section{Theoretical framework}
\label{sec:theory}

\subsection{Background and assumptions}
\label{subsec:background}

We consider a spatially flat Friedmann--Lema\^{i}tre--Robertson--Walker
(FLRW) universe containing pressureless matter and a dark-energy
component characterized by the equation-of-state parameter
$w=p_{\rm DE}/\rho_{\rm DE}$. Radiation is neglected over the
redshift range probed by the observational data ($z\lesssim 2.4$).
The two components are assumed to be separately conserved, implying
no direct energy exchange between matter and dark energy:
\begin{equation}
  \dot{\rho}_{\rm m}+3H\rho_{\rm m}=0,
  \qquad
  \dot{\rho}_{\rm DE}+3H(1+w)\rho_{\rm DE}=0.
  \label{eq:conservation}
\end{equation}
Using $1+z=1/a$, with the present scale factor normalized to unity,
these equations become
\begin{equation}
  \rho_{\rm m}(z)=\rho_{\rm m0}(1+z)^3,
  \qquad
  \frac{d\rho_{\rm DE}}{dz}
  =\frac{3(1+w)}{1+z}\rho_{\rm DE}.
  \label{eq:rho_evolution}
\end{equation}

The background expansion is governed by the Friedmann equation
\begin{equation}
  H^2=\frac{8\pi G}{3}
  \left(\rho_{\rm m}+\rho_{\rm DE}\right),
\end{equation}
where $H=\dot{a}/a$ is the Hubble parameter. We define the
dimensionless expansion rate as $E(z)=H(z)/H_0$, where $H_0$
denotes the present-day Hubble parameter. The matter and
dark-energy density parameters are defined as
\begin{equation}
  \Omega_{\rm m}(z)=\frac{8\pi G\rho_{\rm m}(z)}{3H^2(z)},
  \qquad
  \Omega_{\rm DE}(z)=
  \frac{8\pi G\rho_{\rm DE}(z)}{3H^2(z)}.
\end{equation}
For the spatially flat background considered here, they satisfy
\begin{equation}
  \Omega_{\rm m}(z)+\Omega_{\rm DE}(z)=1.
  \label{eq:flat_constraint}
\end{equation}
The deceleration parameter and the total equation-of-state
parameter are respectively defined as
\begin{equation}
  q=-\frac{\ddot{a}}{aH^2},
  \qquad
  w_{\rm tot}=\frac{2q-1}{3}.
\end{equation}

Our analysis is restricted to the homogeneous background evolution.
In particular, a phantom-like equation of state, $w<-1$, at the
background level does not necessarily imply the existence of a
fundamental phantom field. A consistent description of perturbations
across the phantom divide generally requires additional physical
input \cite{Hu:2004kh,Vikman:2004dc,Cai:2009zp,Fang:2008sn}. Accordingly, the models
considered here are treated as effective descriptions of the
background expansion rather than as theories derived from a
fundamental action.

For the observational analysis, we use the transverse comoving
distance, the Hubble distance, and the volume-averaged distance \cite{Hogg:1999ad},
defined by
\begin{equation}
  D_M(z)=\frac{c}{H_0}
  \int_0^z\frac{dz'}{E(z')},
  \qquad
  D_H(z)=\frac{c}{H(z)},
\end{equation}
and
\begin{equation}
  D_V(z)=
  \left[zD_M^2(z)D_H(z)\right]^{1/3}.
  \label{eq:distances}
\end{equation}
The luminosity distance in a spatially flat universe is
$D_L(z)=(1+z)D_M(z)$. The theoretical distance modulus for
Type Ia supernovae is therefore written as
\begin{equation}
  \mu(z)=5\log_{10}
  \left[\frac{(1+z)D_M(z)}{\mathrm{Mpc}}\right]
  +25+M,
\end{equation}
where $M$ denotes a free additive magnitude offset treated
as a nuisance parameter.

The BAO observables constrain combinations of the cosmological
distances relative to the sound horizon at the drag epoch,
$r_{\rm d}$, such as $D_M(z)/r_{\rm d}$,
$D_H(z)/r_{\rm d}$, and $D_V(z)/r_{\rm d}$.
We treat $r_{\rm d}$ as a free parameter. Consequently,
the analysis does not impose a CMB likelihood or an
early-Universe calibration of the sound horizon.

\subsection{Density-fraction parametrisation and the endpoint
\texorpdfstring{$(u,v)$}{(u,v)} form}
\label{subsec:parametrisation}

\paragraph{Density-fraction form.}

We introduce the dark-energy density parameter
\begin{equation}
  x\equiv\Omega_{\rm DE}
  =\frac{\rho_{\rm DE}}{\rho_{\rm m}+\rho_{\rm DE}},
  \qquad
  \Omega_{\rm m}=1-x.
\end{equation}
Following the linear density-fraction parametrisation of
Xie \emph{et al.} \cite{Lei:2013pea} and the dark-energy-fraction
approach discussed by Tarrant \emph{et al.} \cite{Tarrant:2013xka},
we consider an equation of state that depends linearly on the
evolving matter fraction. We write it as
\begin{equation}
  w=-1+\epsilon(\Omega_c-\Omega_{\rm m})
   =-1+\epsilon(\Omega_c-1+x),
  \label{eq:w_DF}
\end{equation}
where $\epsilon$ controls the response of the equation of state
to the matter fraction, while $\Omega_c$ denotes the matter
fraction at which the phantom divide, $w=-1$, is reached,
provided that the cosmological trajectory attains this value.
In particular,
\begin{equation}
  \frac{dw}{d\Omega_{\rm m}}=-\epsilon.
\end{equation}
For $\epsilon=0$, the model reduces to $\Lambda$CDM independently
of $\Omega_c$, making $\Omega_c$ unidentifiable in this limit.
In a spatially flat universe containing only matter and dark
energy, Eq.~\eqref{eq:w_DF} is algebraically equivalent to a
linear expansion in $\Omega_{\rm DE}$. We adopt this expression
as a phenomenological parametrisation over the late-time
interval of interest, rather than as a controlled expansion
valid at arbitrary densities.

\paragraph{Background evolution.}

Differentiating $x$ with respect to redshift and using
Eq.~\eqref{eq:rho_evolution}, we obtain the autonomous evolution
equation
\begin{equation}
  \frac{dx}{dz}
  =\frac{3wx(1-x)}{1+z},
  \qquad
  x(0)=1-\Omega_{\rm m0},
  \label{eq:dxdz}
\end{equation}
where $w$ is given by Eq.~\eqref{eq:w_DF}. Once $x(z)$ is
determined, the expansion rate and the dark-energy density
follow algebraically:
\begin{equation}
  E^2(z)=
  \frac{\Omega_{\rm m0}(1+z)^3}{1-x(z)},
\end{equation}
and
\begin{equation}
  \frac{\rho_{\rm DE}(z)}{\rho_{\rm DE,0}}
  =(1+z)^3
  \frac{\Omega_{\rm m0}}{1-\Omega_{\rm m0}}
  \frac{x(z)}{1-x(z)}.
  \label{eq:E2_rho}
\end{equation}
The deceleration parameter is expressed as
\begin{equation}
  q(z)=\frac{1}{2}\left[1+3w(z)x(z)\right].
\end{equation}

In the limit $\epsilon=0$, the model recovers the standard
$\Lambda$CDM expansion history,
\begin{equation}
  E^2(z)=
  \Omega_{\rm m0}(1+z)^3+1-\Omega_{\rm m0}.
\end{equation}
For general $\epsilon$, the background evolution does not
generally admit a simple explicit expression for $H(z)$.
We therefore integrate Eq.~\eqref{eq:dxdz} numerically for
each point in the parameter space. Parameter combinations
for which the numerical integration fails or for which
$1-x\leq0$ within the redshift interval of interest are
excluded from the likelihood analysis.

It is also useful to express the evolution in terms of the
e-folding variable $N=\ln a$. Equation~\eqref{eq:dxdz}
then takes the autonomous form
\begin{equation}
  \frac{dx}{dN}
  =3x(1-x)(A-\epsilon x),
  \label{eq:dxdN}
\end{equation}
where
\begin{equation}
  A=1+\epsilon(1-\Omega_c),
  \qquad
  B=A-\epsilon=1-\epsilon\Omega_c.
\end{equation}
The fixed points of this system are
\begin{equation}
  x=0,\qquad x=1,\qquad
  x_*=\frac{A}{\epsilon},
\end{equation}
where the third fixed point exists for $\epsilon\neq0$.
The corresponding eigenvalues, obtained by linearising
the autonomous equation around each fixed point, are
\begin{equation}
  \lambda_0=3A,\qquad
  \lambda_1=-3B,\qquad
  \lambda_*=\frac{3AB}{\epsilon}.
\end{equation}

For $A,B>0$, the equation of state remains negative throughout
the physical interval $0<x<1$, since its endpoint values are
$w(0)=-A$ and $w(1)=-B$. In this case, the interior fixed point
lies outside the physical interval. The fixed point $x=0$ is
unstable for increasing $N$ and therefore acts as a past
attractor, whereas $x=1$ is stable and acts as a future
dark-energy-dominated attractor. Along trajectories approaching
$x=1$, the asymptotic deceleration parameter is
\begin{equation}
  q_\infty=-1+\frac{3}{2}\epsilon\Omega_c,
\end{equation}
so that asymptotic acceleration occurs when
$\epsilon\Omega_c<2/3$.

When $AB<0$, the fixed point $x_*=A/\epsilon$ lies within
the physical interval $0<x<1$. At this point, $w=0$.
Uniqueness of solutions to the autonomous differential
equation prevents distinct trajectories from crossing this
fixed point. Consequently, the presence of an interior
fixed point can restrict the range of density fractions
accessible to a given cosmological trajectory. The cases
$A=0$ or $B=0$ correspond to non-hyperbolic boundary fixed
points and must be examined directly using
Eq.~\eqref{eq:dxdN}.

\paragraph{Endpoint form.}

To investigate the prior dependence of phantom crossing,
we introduce two endpoint parameters,
\begin{equation}
  u\equiv\epsilon(\Omega_c-1),
  \qquad
  v\equiv\epsilon\Omega_c.
\end{equation}
In terms of these parameters, the equation of state becomes
\begin{equation}
  w=-1+u(1-x)+vx.
  \label{eq:uv}
\end{equation}
The quantities $-1+u$ and $-1+v$ represent the limiting
values of the equation of state at $x=0$ and $x=1$,
respectively, corresponding to the matter-dominated and
dark-energy-dominated endpoints. The autonomous evolution
parameters can equivalently be written as
\begin{equation}
  A=1-u,\qquad B=1-v.
\end{equation}

For $u\neq v$, the inverse transformation is
\begin{equation}
  \epsilon=v-u,
  \qquad
  \Omega_c=\frac{v}{v-u},
\end{equation}
with Jacobian
\begin{equation}
  \left|
  \frac{\partial(u,v)}
  {\partial(\epsilon,\Omega_c)}
  \right|=|\epsilon|.
\end{equation}
Consequently, a uniform prior in $(\epsilon,\Omega_c)$
does not correspond to a uniform prior in $(u,v)$. In
particular, the induced prior density in the endpoint
variables is proportional to $1/|v-u|$ within the
transformed prior support. Thus, assigning independent
uniform priors to $u$ and $v$ constitutes a distinct
prior prescription rather than a simple re-expression
of the baseline prior.

The independent endpoint parametrisation also admits the
constant-$w$ limit $u=v\neq0$, for which
\begin{equation}
  w=-1+u.
\end{equation}
This limit is not contained in the original
$(\epsilon,\Omega_c)$ parametrisation, since $u=v$
implies $\epsilon=0$ and hence $u=v=0$, corresponding
to $\Lambda$CDM. The independent endpoint parametrisation
therefore extends the original density-fraction family
to a broader two-endpoint description that includes
constant-$w$ cosmologies.

The endpoint values determine the behaviour of $w(x)$
over the physical interval:
\begin{itemize}
  \item $uv<0$: the equation of state crosses $w=-1$
  between the two endpoints;
  \item $u,v>0$: the equation of state remains above $-1$;
  \item $u,v<0$: the equation of state remains below $-1$;
  \item $u=v$: the equation of state is constant, corresponding
  to the $w$CDM limit of the endpoint parametrisation.
\end{itemize}
The case $u=v=0$ corresponds to $\Lambda$CDM. The crossing
classification above describes the dependence of $w$ on
the density fraction $x$; an actual cosmological crossing
also requires the background trajectory to reach the
corresponding value of $x$.

Our baseline prior, $0\leq\Omega_c\leq1$ and
$\epsilon\in[-2,2]$, implies
\begin{equation}
  uv=\epsilon^2\Omega_c(\Omega_c-1)\leq0.
\end{equation}
It therefore restricts the endpoint equation-of-state
histories to those with opposite-sign endpoint parameters
or with one endpoint on the phantom divide. However, this
does not guarantee that a crossing occurs within the
observationally relevant redshift interval, or even that
the corresponding density fraction is reached by a given
cosmological trajectory. To investigate the role of the prior more generally, we also consider a
prior uniform in $(u,v)\in[-1,1]^2$ restricted to $uv\le0$ (prior P2).
This restriction is equivalent to $\Omega_c\in[0,1]$, and P2 equals the
baseline prior reweighted by the Jacobian $|\epsilon|$ and truncated to
$|u|,|v|\le1$. Priors that allow $uv>0$ correspond to
$\Omega_c\notin[0,1]$ and are not considered here. The resulting
comparison is presented in Sec.~\ref{subsec:crossing} (Table~\ref{tab:endpoint}).

\subsection{Phantom crossing and density extrema}
\label{subsec:crossing}

For $\epsilon\neq0$, Eq.~\eqref{eq:w_DF} shows that the
phantom divide, $w=-1$, is reached when
\begin{equation}
  \Omega_{\rm m}(z_c)=\Omega_c,
  \qquad
  \Longleftrightarrow
  \qquad
  x(z_c)=1-\Omega_c,
  \label{eq:crossing_condition}
\end{equation}
provided that the cosmological trajectory reaches this value.
The evolution equation in terms of the e-folding variable
$N=\ln a$, Eq.~\eqref{eq:dxdN}, is a one-dimensional
autonomous system. Consequently, a non-constant trajectory
is monotonic between its fixed points and cannot reverse
direction along its evolution. A reachable phantom-divide
crossing is therefore unique within this parametrisation.

On the branch $A,B>0$, with $0<\Omega_c<1$ and
$0<\Omega_{\rm m0}<1$, the trajectory connects the
matter-dominated and dark-energy-dominated fixed points.
A finite crossing therefore exists for $\epsilon\neq0$.
It occurs in the past when
$\Omega_c>\Omega_{\rm m0}$, at the present epoch when
$\Omega_c=\Omega_{\rm m0}$, and in the future when
$\Omega_c<\Omega_{\rm m0}$. This classification applies
to the $A,B>0$ branch; other parameter regions can have
different accessible trajectories.

\paragraph{Implicit solution and crossing redshift.}

The autonomous equation in Eq.~\eqref{eq:dxdN} is separable.
For $AB\neq0$, an antiderivative of the separated equation
can be written as
\begin{equation}
  F(x)=
  \frac{\ln x}{A}
  -\frac{\ln(1-x)}{B}
  +\frac{\epsilon}{AB}\ln|A-\epsilon x|,
  \label{eq:F}
\end{equation}
where
\begin{equation}
  A=1+\epsilon(1-\Omega_c),
  \qquad
  B=1-\epsilon\Omega_c.
\end{equation}
The evolution consequently satisfies
\begin{equation}
  F\big(x(z)\big)-F\big(x(0)\big)
  =-3\ln(1+z).
\end{equation}
If the crossing value $x_c=1-\Omega_c$ belongs to the
same trajectory as the present value
$x(0)=1-\Omega_{\rm m0}$, the corresponding crossing
redshift is
\begin{equation}
  z_c=
  \exp\left[
  \frac{F(1-\Omega_{\rm m0})-F(1-\Omega_c)}{3}
  \right]-1.
  \label{eq:zc}
\end{equation}
The degenerate cases $A=0$ or $B=0$ require the
corresponding limiting antiderivative of the separated
equation. The analytical expression in Eq.~\eqref{eq:zc}
is used as an independent check of the numerical
background evolution.

\paragraph{Density extremum at the crossing.}

The dark-energy conservation equation,
Eq.~\eqref{eq:rho_evolution}, implies that
\begin{equation}
  \left.\frac{d\rho_{\rm DE}}{dz}\right|_{z_c}=0,
\end{equation}
because $1+w(z_c)=0$. Differentiating the conservation
equation once more and using
$dw/dz=\epsilon\,dx/dz$, together with
Eq.~\eqref{eq:dxdz} evaluated at the crossing, gives
\begin{equation}
  \left.
  \frac{d^2\rho_{\rm DE}}{dz^2}
  \right|_{z_c}
  =
  -\frac{9\epsilon\Omega_c(1-\Omega_c)}
  {(1+z_c)^2}\rho_{\rm DE}(z_c).
  \label{eq:second_derivative}
\end{equation}
For $0<\Omega_c<1$ and positive dark-energy density,
the crossing therefore corresponds to a local maximum
of $\rho_{\rm DE}$ for $\epsilon>0$ and a local minimum
for $\epsilon<0$. Thus, the sign of $\epsilon$ determines
the nature of the density extremum.

The amplitude of this extremum relative to the present
dark-energy density can be expressed as
\begin{equation}
  \Delta_{\rm DE}\equiv
  \frac{\rho_{\rm DE}(z_c)}{\rho_{\rm DE,0}}-1
  =
  (1+z_c)^3
  \frac{\Omega_{\rm m0}}{1-\Omega_{\rm m0}}
  \frac{1-\Omega_c}{\Omega_c}-1.
  \label{eq:DeltaDE}
\end{equation}
This expression follows from the relation between the
dark-energy density and its fractional contribution in
a spatially flat universe containing separately conserved
matter and dark energy. The occurrence of a local density
extremum at a regular $w=-1$ crossing is a consequence
of energy conservation and is not specific to the
density-fraction parametrisation considered here.

\paragraph{Statistical occurrence of phantom crossing.}

Although a crossing can occur along an individual
cosmological trajectory, its occurrence within the
redshift range probed by the observations is not
guaranteed for every allowed parameter combination.
We therefore quantify the crossing behaviour using
the posterior samples of the model. In particular,
we consider a crossing within
\begin{equation}
  0<z_c\leq 2.33,
  \label{eq:crossing_interval}
\end{equation}
where $2.33$ corresponds to the highest effective
redshift of the DESI DR2 BAO measurements considered
in this analysis.

For each sampled parameter combination, we determine
whether $1+w(z)$ changes sign within this interval.
The posterior crossing fraction is defined as
\begin{equation}
  f_{\rm cross}^{\rm post}
  =
  \frac{N_{\rm cross}^{\rm post}}
       {N_{\rm valid}^{\rm post}},
  \label{eq:posterior_crossing_fraction}
\end{equation}
where $N_{\rm cross}^{\rm post}$ is the number of valid
posterior samples exhibiting a crossing in the specified
redshift interval and $N_{\rm valid}^{\rm post}$ is the
total number of valid posterior samples considered.
The corresponding prior crossing fraction is calculated
in the same manner, using samples drawn from the adopted
prior distribution:
\begin{equation}
  f_{\rm cross}^{\rm prior}
  =
  \frac{N_{\rm cross}^{\rm prior}}
       {N_{\rm valid}^{\rm prior}}.
  \label{eq:prior_crossing_fraction}
\end{equation}
The same physical-validity criteria are applied when
constructing the prior and posterior fractions. Comparing
these two quantities allows us to assess whether the
observational likelihood increases or decreases the
relative weight assigned to crossing histories.

We also distinguish between the two possible types of
density extrema. According to Eq.~\eqref{eq:second_derivative},
crossings associated with $\epsilon>0$ correspond to
local maxima of $\rho_{\rm DE}$, whereas those with
$\epsilon<0$ correspond to local minima. For samples
exhibiting a crossing within the specified interval,
we further reconstruct the conditional distributions
of the crossing redshift $z_c$ and the relative density
extremum $\Delta_{\rm DE}$.

The resulting crossing fractions must be interpreted
in the context of the adopted prior measure. In
particular, the parameters $(\epsilon,\Omega_c)$ and
the endpoint variables $(u,v)$ provide different ways
of specifying the equation-of-state history, but uniform
priors in these two parameter spaces do not generally
induce the same probability measure on the cosmological
histories. We therefore compare the crossing statistics
obtained with the baseline parametrisation against those
from the alternative endpoint-prior prescription.
This comparison allows us to assess the sensitivity
of the inferred crossing probability to the adopted
prior construction.

For the baseline prior, 56.3\% of prior histories cross $w=-1$ in
$0<z_c\le2.33$, compared with posterior fractions of 82.8\% for
Union3.1, 63.4\% for Pantheon+, and 66.1\% for Pantheon+\&SH0ES
(Table~\ref{tab:endpoint}). Since the prior crossing fraction already
exceeds one half, the posterior fraction alone does not quantify the
strength of the update. We therefore compare the prior and posterior
odds using
\begin{equation}
K \equiv
\frac{P_{\rm post}/(1-P_{\rm post})}
     {P_{\rm prior}/(1-P_{\rm prior})},
\end{equation}
where $P_{\rm prior}$ and $P_{\rm post}$ are the prior and posterior
crossing fractions. For the baseline prior, $\ln K\simeq1.32$
($K\simeq3.7$) for Union3.1, $\ln K\simeq0.30$ for Pantheon+, and
$\ln K\simeq0.41$ for Pantheon+\&SH0ES. Across the three endpoint
priors, $\ln K$ ranges from approximately 1.3 to 1.6 for Union3.1 and
from 0.0 to 0.4 for the two Pantheon+ combinations
(Table~\ref{tab:odds}). On the scale adopted here, this is a weak update
for Union3.1 and an inconclusive update for the Pantheon+ analyses.

The crossing criterion can count histories that cross $w=-1$ by an
arbitrarily small amount. We therefore also consider a robust crossing,
requiring $\max(1+w)>\delta$ and $\min(1+w)<-\delta$ over
$0\le z\le2.33$. For the baseline prior and $\delta=0.05$, the prior
fraction is 39.5\%, compared with 64.6\% for Union3.1, 37.1\% for
Pantheon+, and 32.4\% for Pantheon+\&SH0ES. The corresponding values of
$\ln K$ are 1.03, $-0.10$, and $-0.31$. At $\delta=0.10$, they are
0.86, $-0.60$, and $-1.07$, respectively (Table~\ref{tab:thr}).
Thus, the Union3.1 update persists under this finite-amplitude
criterion, whereas the Pantheon+ analyses do not show an update towards
robust crossing. The same qualitative pattern is found for the
alternative endpoint priors (Table~\ref{tab:odds}).

Under the baseline prior, the probability of $\Omega_c>\Omega_{m0}$—a
necessary, but not sufficient, condition for a crossing within the
finite redshift interval—increases from 0.67 in the prior to 0.87 for
Union3.1. It remains approximately unchanged for Pantheon+ (0.67 in
both prior and posterior) and changes only from 0.67 to 0.68 for
Pantheon+\&SH0ES. The crossing fraction is therefore sensitive to the
data combination and the adopted prior measure. It should be
interpreted as a prior- and model-conditional posterior probability,
not as a model-independent detection of phantom-divide crossing.

\begin{table}[!htbp]
\caption{Robust crossing fraction for the baseline prior (P0) as a
function of the amplitude threshold $\delta$: histories must cross
$w=-1$ in $0<z_c\le2.33$ and satisfy $\max(1+w)>\delta$ and
$\min(1+w)<-\delta$ on $0\le z\le2.33$. Entries are prior or posterior
percentages, with $\ln K$ (the log odds update) in parentheses.
Estimated with $4\times10^5$ prior draws and $8\times10^4$ posterior
samples per dataset; Monte Carlo error $\lesssim 0.3$ pp ($\lesssim 0.6$ pp including chain autocorrelation).}
\label{tab:thr}
\begin{ruledtabular}
\begin{tabular}{lcccc}
$\delta$ & Prior & Union3.1 & Pantheon+ & Pantheon+\&SH0ES \\
\hline
0    & 56.2 & 83.1 (1.34) & 63.1 (0.29)  & 65.5 (0.39) \\
0.02 & 47.7 & 74.3 (1.15) & 50.1 (0.10)  & 48.4 (0.03) \\
0.05 & 39.5 & 64.6 (1.03) & 37.1 ($-$0.10) & 32.4 ($-$0.31) \\
0.10 & 29.6 & 49.7 (0.86) & 18.7 ($-$0.60) & 12.6 ($-$1.07) \\
\end{tabular}
\end{ruledtabular}
\end{table}

\begin{table}[!htbp]
\caption{Log odds update $\ln K$ for crossing under the three endpoint
priors of Table~\ref{tab:endpoint}, without an amplitude threshold
($\delta=0$) and with $\delta=0.05$ (Table~\ref{tab:thr}). Differences between independent resamplings are $\lesssim0.05$ in ln K.}
\label{tab:odds}
\begin{ruledtabular}
\begin{tabular}{lcccccc}
 & \multicolumn{3}{c}{$\delta=0$} & \multicolumn{3}{c}{$\delta=0.05$} \\
Prior & U3.1 & PP & PP\&S & U3.1 & PP & PP\&S \\
\hline
P0 & 1.34 & 0.29 & 0.39 & 1.03 & $-$0.10 & $-$0.31 \\
P1 & 1.42 & 0.41 & 0.42 & 0.99 & $-$0.08 & $-$0.36 \\
P2 & 1.62 & 0.01 & 0.06 & 1.50 & $-$0.04 & $-$0.18 \\
\end{tabular}
\end{ruledtabular}
\end{table}

\begin{table}[!htbp]
\caption{Dependence of the phantom-divide crossing fraction on the
endpoint prior. A history is counted as crossing if $w(z_c)=-1$ for some
$0<z_c\le 2.33$. ``Prior'' is the crossing fraction among draws from the
prior alone; the last three columns are posterior fractions for the three
supernova samples (all with CC+DESI~DR2 BAO). P0 is the baseline prior.
P1 and P2 are obtained from P0 by importance reweighting of the same
chains. Statistical uncertainties from the number of samples are at the
few-tenths-of-a-percent level, and are somewhat larger once chain
autocorrelation is included.}
\label{tab:prior_dep}
\begin{ruledtabular}
\begin{tabular}{llcccccc}
 & Definition & $uv\le 0$ & $\Omega_{m0}$ range & Prior (\%) &
 Union3.1 (\%) & Pantheon+ (\%) & Pantheon+\&SH0ES (\%) \\
\hline
P0 & $\epsilon\in[-2,2]$, $\Omega_c\in[0,1]$ uniform
   & automatic$^{a}$ & $[0.05,\,0.6]$ & 56.3 & 82.8 & 63.4 & 66.1 \\
P1 & as P0 & automatic$^{a}$ & $[0.25,\,0.35]$ & 60.2 & 85.9 & 69.5 & 70.0 \\
P2 & $u,v\in[-1,1]$ uniform$^{b}$ & imposed & $[0.05,\,0.6]$
   & 64.0 & 89.8 & 64.4 & 65.8 \\
\end{tabular}
\end{ruledtabular}
\label{tab:endpoint}
\footnotetext[1]{Since $uv=\epsilon^{2}\Omega_c(\Omega_c-1)$, the condition $uv\le0$ is equivalent to $\Omega_c\in[0,1]$.}
\footnotetext[2]{Uniform in $(u,v)$ restricted to $uv\le 0$. Because $du\,dv=|\epsilon|\,d\epsilon\,d\Omega_c$, this is the P0 prior reweighted by $|\epsilon|$ inside the allowed region.}
\end{table}

\subsection{CPL and the other comparison models}
\label{subsec:comparison}

\paragraph{wCDM and CPL.}

To assess the observational performance of the
density-fraction model, we compare it with flat
$\Lambda$CDM, constant-$w$ dark energy (wCDM), and
the Chevallier--Polarski--Linder (CPL) parametrisation
\cite{Chevallier:2000qy,Linder:2002et}. The CPL equation of
state is given by
\begin{equation}
  w_{\rm CPL}(z)=w_0+w_a\frac{z}{1+z},
  \label{eq:wCPL}
\end{equation}
where $w_0$ and $w_a$ describe its present value and
redshift evolution, respectively. Integrating
Eq.~\eqref{eq:rho_evolution} gives the corresponding
dimensionless expansion rate:
\begin{equation}
  E^2(z)=
  \Omega_{\rm m0}(1+z)^3
  +(1-\Omega_{\rm m0})
  (1+z)^{3(1+w_0+w_a)}
  \exp\left(-\frac{3w_a z}{1+z}\right).
  \label{eq:E2_CPL}
\end{equation}
The wCDM model is recovered by setting $w_a=0$,
while $\Lambda$CDM corresponds to $w_0=-1$ and
$w_a=0$.

All models share the nuisance parameters $r_{\rm d}$
and $M$. Including $H_0$ and $\Omega_{\rm m0}$, the
numbers of fitted parameters are $4$ for $\Lambda$CDM,
$5$ for wCDM, and $6$ for both CPL and the
density-fraction model. Thus, the two evolving models
have the same nominal number of fitted parameters,
allowing their comparison to focus on the functional
form of $w(z)$ rather than on differences in parameter
count. The density-fraction model reduces to
$\Lambda$CDM when $\epsilon=0$. Its extended endpoint
representation also permits the constant-$w$ limit
$u=v$, although generic points on this line are not
contained in the original $(\epsilon,\Omega_c)$
parametrisation.

\paragraph{Local matching to CPL.}

To investigate the distinguishability of the two
evolving dark-energy descriptions, we first construct
a CPL history that matches the present-day equation
of state and its first redshift derivative for each
density-fraction history. Evaluating
Eq.~\eqref{eq:w_DF} at $z=0$ gives
\begin{equation}
  w_0=-1+\epsilon(\Omega_c-\Omega_{\rm m0}).
\end{equation}
Furthermore, using Eq.~\eqref{eq:dxdz}, the first
derivative of the density-fraction equation of state
at the present epoch is
\begin{equation}
  \left.\frac{dw}{dz}\right|_{0}
  =
  3\epsilon w_0\Omega_{\rm m0}
  (1-\Omega_{\rm m0}).
\end{equation}
Since $dw_{\rm CPL}/dz|_{z=0}=w_a$, the local matching
conditions become
\begin{equation}
  w_0=-1+\epsilon(\Omega_c-\Omega_{\rm m0}),
  \qquad
  w_a=
  3\epsilon w_0\Omega_{\rm m0}(1-\Omega_{\rm m0}).
  \label{eq:matching}
\end{equation}
Equivalently, in the endpoint representation,
\begin{equation}
  w_0=-1+u\Omega_{\rm m0}
  +v(1-\Omega_{\rm m0}),
\end{equation}
and
\begin{equation}
  w_a=
  3(v-u)w_0\Omega_{\rm m0}
  (1-\Omega_{\rm m0}).
\end{equation}
The mapping remains well defined in the
$\Lambda$CDM limit, where $\epsilon\rightarrow0$
gives $w_0=-1$ and $w_a=0$, even though $\Omega_c$
is unidentifiable in that limit. This construction
is purely local: it does not imply that the two
equation-of-state histories remain identical at
higher redshifts. Moreover, the mapped CPL parameters
inherit the prior measure of the original
$(\epsilon,\Omega_c)$ distribution and therefore
do not represent a CPL posterior obtained under
independent priors on $(w_0,w_a)$.

To examine how the difference between the two
histories propagates into background observables, we
define
\begin{equation}
  \Delta X \equiv X_{\rm DF}-X_{\rm CPL},
\end{equation}
where the two predictions are evaluated at fixed
$H_0$ and $\Omega_{\rm m0}$, with the CPL history
locally matched according to Eq.~\eqref{eq:matching}.
By construction, the equation-of-state difference
and its first derivative vanish at the present epoch.
The leading contribution can therefore be expressed as
\begin{equation}
  \Delta w(z)=\kappa z^2+\mathcal{O}(z^3),
  \qquad
  \kappa=\frac{\Delta w''(0)}{2}.
\end{equation}
Propagating this difference through the dark-energy
conservation equation and the Friedmann equation gives
\begin{align}
  \Delta\ln\rho_{\rm DE}(z)
  &=
  3\int_0^z
  \frac{\Delta w(z')}{1+z'}\,dz'
  =
  \kappa z^3+\mathcal{O}(z^4),
  \\
  \frac{\Delta H}{H_0}
  &=
  \frac{(1-\Omega_{\rm m0})\kappa}{2}
  z^3+\mathcal{O}(z^4),
  \\
  \Delta D_M
  &=
  -\frac{c}{H_0}
  \frac{(1-\Omega_{\rm m0})\kappa}{8}
  z^4+\mathcal{O}(z^5).
  \label{eq:suppression}
\end{align}
These expressions demonstrate how differences that
appear in the equation-of-state histories are
suppressed when propagated into the expansion rate
and, more strongly, into the comoving distance.
This provides an analytical explanation for the
possible near-degeneracy of the two parametrisations
in late-time background observables, which we
investigate numerically in
Sec.~\ref{sec:cpl_distinguish}.

Their asymptotic behaviours can nevertheless differ.
On trajectories approaching the matter-dominated
fixed point $x=0$, the density-fraction model approaches
\begin{equation}
  w_{\rm early}=-1+\epsilon(\Omega_c-1),
\end{equation}
whereas the CPL parametrisation approaches
\begin{equation}
  w_{\rm CPL}(z\rightarrow\infty)=w_0+w_a.
\end{equation}
These limiting values depend on different combinations
of the parameters and need not coincide even when
the present-day equation of state and its first
derivative are matched. The asymptotic expressions
characterise the mathematical behaviour of the
parametrisations and are not intended to imply
observational constraints at arbitrarily high redshift.

\paragraph{Covariance-weighted separation.}

To quantify the residual difference between the two
models at the observed redshifts, we define the
covariance-weighted squared separation
\begin{equation}
  S=
  \left(\boldsymbol{d}_{\rm CPL}
  -\boldsymbol{d}_{\rm DF}\right)^T
  C^{-1}
  \left(\boldsymbol{d}_{\rm CPL}
  -\boldsymbol{d}_{\rm DF}\right),
  \label{eq:S}
\end{equation}
where $\boldsymbol{d}_{\rm DF}$ and
$\boldsymbol{d}_{\rm CPL}$ denote the noiseless
predictions of the density-fraction and CPL models,
respectively, evaluated at the redshifts of the
cosmic chronometer, BAO and Union3.1 supernova
measurements. The data vector contains the
corresponding observables used in the likelihood,
and $C$ denotes their adopted observational
covariance matrix, constructed from the individual
dataset covariance blocks. The supernova magnitude
offset $M$ is profiled over when evaluating the
separation.

We evaluate $S$ for $N_s=128$ posterior samples drawn at random, without
replacement, from the post-burn-in CC+BAO+Union3.1 chain, and repeat this with
three random seeds ($384$ histories in total). For each
sample, $\boldsymbol d_{\rm DF}$ is computed from its
$(H_0,\Omega_{m0},\epsilon,\Omega_c,r_d)$. Three CPL predictions are
compared with it: (i) the locally matched CPL history of
Eq.~(\ref{eq:matching}) with the same $H_0$, $\Omega_{m0}$ and $r_d$
($S_{\rm local}$); (ii) the CPL history that minimises $S$ over
$(w_0,w_a)$ with $H_0$, $\Omega_{m0}$ and $r_d$ held fixed
($S_{\rm refit}^{(w_0,w_a)}$); and (iii) the CPL history that minimises
$S$ over all CPL parameters, $(w_0,w_a,H_0,\Omega_{m0},r_d)$
($S_{\rm refit}^{\rm full}$). In all cases the supernova offset $M$ is
profiled analytically. The minimisations start from the locally matched
values and from $(w_0,w_a)=(-1,0)$, and the lower result is kept, with
$w_0\in[-3,1]$, $w_a\in[-6,6]$, $H_0\in[40,110]$,
$\Omega_{m0}\in[0.05,0.6]$ and $r_d\in[100,200]$~Mpc. The data vector
contains the 30 cosmic-chronometer, 13 DESI DR2 BAO and 22 Union3.1
supernova measurements, with a block-diagonal covariance built from the
likelihood covariances.

\section{Data and methodology}
\label{sec:data}

\subsection{Cosmic Chronometer Data}
\label{subsec:Cosmic Chronometer}

The Cosmic Chronometer (CC) method provides a direct, model-independent determination of the Hubble expansion rate $H(z)$ \cite{Simon:2004tf,Stern:2009ep,Moresco:2012jh}. In this work we use a compilation of 30 differential-age (DA) measurements of $H(z)$ covering the redshift range $0.07\lesssim z\lesssim1.965$ \cite{Aljaf:2020eqh}, drawn from the original analyses \cite{Jimenez:2003iv,Simon:2004tf,Stern:2009ep,Moresco:2012jh,Zhang:2012mp,Moresco:2015cya,Moresco:2016mzx,Ratsimbazafy:2017vga}. The method is based on estimating the differential ages of passively evolving, massive galaxies at nearby redshifts. Since the cosmic scale factor is related to cosmic time through
\begin{equation}
    H(z)=-\frac{1}{1+z}\frac{\mathrm{d}z}{\mathrm{d}t},
\end{equation}
the measured age difference $\mathrm{d}t/\mathrm{d}z$ between two galaxy populations gives $H(z)$ directly \cite{Jimenez:2001gg}. The measurements therefore probe the expansion rate without assuming a cosmological model or a parametrization of $H(z)$, which makes the CC data well suited to constraining the $\Omega_{\rm DE}$ ODE model.\\

For a given parameter set $\boldsymbol{\theta}=\{H_0,\Omega_{m0},\epsilon,\Omega_c\}$, the theoretical expansion rate is
\begin{equation}
    H(z)=H_0\sqrt{\frac{\Omega_{m0}(1+z)^3}{1-\Omega_{\rm DE}(z)}},
\end{equation}
where $\Omega_{\rm DE}(z)$ is obtained by integrating the ODE
\begin{equation}
    \frac{\mathrm{d}\Omega_{\rm DE}}{\mathrm{d}z}=\frac{3\,w\,\Omega_{\rm DE}\left(1-\Omega_{\rm DE}\right)}{1+z},
    \qquad \Omega_{\rm DE}(0)=1-\Omega_{m0},
\end{equation}
with $w=-1+\epsilon\left[\Omega_c-\left(1-\Omega_{\rm DE}\right)\right]$. Parameter sets for which the integration fails, or for which $1-\Omega_{\rm DE}\le0$ or $E^2\le0$ at any redshift, are assigned zero likelihood.\\

The chi-square statistic is
\begin{equation}
    \chi^2_{\rm CC}
    =
    \sum_{i=1}^{30}
    \frac{\left[H(\boldsymbol{\theta},z_i)-H_{\rm obs}(z_i)\right]^2}
    {\sigma^2(z_i)},
\end{equation}
where $H_{\rm obs}(z_i)$ and $\sigma(z_i)$ are the observed Hubble parameter and its $1\sigma$ uncertainty. The corresponding likelihood is
\begin{equation}
    \ln\mathcal{L}_{\rm CC}=-\frac{1}{2}\chi^2_{\rm CC}.
\end{equation}
We adopt uniform priors $H_0\in[50,100]$~km~s$^{-1}$~Mpc$^{-1}$, $\Omega_{m0}\in[0.05,0.60]$, $\epsilon\in[-2,2]$ and $\Omega_c\in[0,1]$. The posterior is sampled with the affine-invariant ensemble sampler \texttt{emcee} \cite{Foreman-Mackey:2012any,Hogg:2017akh}\\

\begin{figure}[htbp]
\centering
\includegraphics[width=0.68\linewidth]{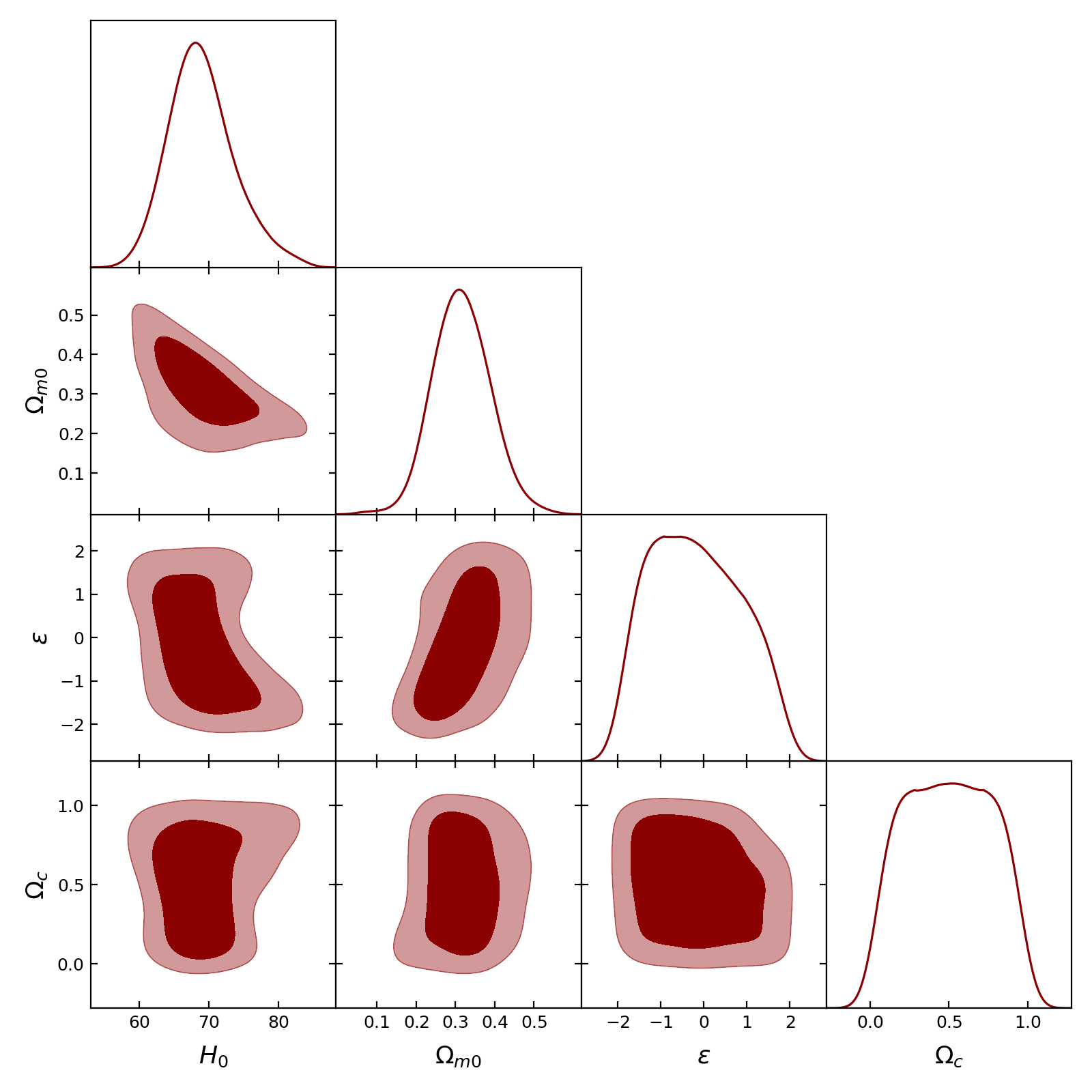}
\caption{Corner plot \cite{Lewis:2019xzd} showing the 1D marginalized posterior distributions and 2D joint confidence regions (\(1\sigma\) and \(2\sigma\)) for the parameters \(H_0\), \(\Omega_{m0}\), \(\epsilon\), and \(\Omega_c\) of the ODE model, constrained by the Cosmic Chronometers (CC) dataset.}
    \label{fig:CC_corner}
\end{figure}

The two-dimensional and marginalised one-dimensional posterior distributions obtained from the CC data alone are shown in the triangle plot of Fig.~\ref{fig:CC_corner}. The dark and light shaded regions correspond to the $68\%$ and $95\%$ credible regions, respectively, for the four sampled parameters $(H_0,\Omega_{m0},\epsilon,\Omega_c)$.\\

The marginalized posterior distributions indicate that the CC data provide meaningful constraints on the present-day Hubble parameter and matter density, while the additional model parameters $\epsilon$ and $\Omega_c$ remain weakly constrained. The posterior distributions of these parameters are broad and substantially influenced by the adopted prior ranges, reflecting the limited sensitivity of the CC measurements to the detailed evolution of the dark-energy component. In particular, the value $\epsilon=0$, corresponding to the $\Lambda$CDM limit of the model, lies within the 68\% credible interval. Thus, the CC data alone do not provide significant evidence for a departure from the standard cosmological scenario.\\

Overall, the CC-only analysis demonstrates that the $\Omega_{\rm DE}$ ODE model provides a satisfactory description of the observed expansion-rate data and remains consistent with the $\Lambda$CDM limit. However, the broad posterior distributions and parameter degeneracies show that CC measurements alone are insufficient to tightly constrain the additional degrees of freedom of the model. This motivates the inclusion of complementary cosmological probes, particularly BAO and supernova observations, in the subsequent combined analysis to obtain more stringent constraints on the model parameters.

\subsection{Baryon Acoustic Oscillation Data}
\label{subsec:BAO}

Baryon Acoustic Oscillations (BAO) provide a geometric probe of the expansion history through the characteristic scale imprinted in the spatial distribution of matter \cite{SDSS:2005xqv,2dFGRS:2005yhx,eBOSS:2020yzd}. This scale acts as a standard ruler and constrains cosmological distances at several effective redshifts. We use the BAO measurements from the second data release (DR2) of the Dark Energy Spectroscopic Instrument (DESI) \cite{DESI:2025zgx,DESI:2025zpo}, which combine galaxy and quasar tracers with the high-redshift Ly$\alpha$ forest and constrain the expansion history over a broad redshift range.\\

We use the combined ``ALL\_GCcomb'' Gaussian BAO data vector, which contains 13 measurements of the transverse, radial and isotropic BAO distance indicators, $D_M(z)/r_d$, $D_H(z)/r_d$ and $D_V(z)/r_d$, where $r_d$ is the sound horizon at the drag epoch. The data cover $0.295\leq z_{\rm eff}\leq2.330$ and include the BGS, LRG, ELG, QSO and Ly$\alpha$ tracers. The full $13\times13$ covariance matrix is used in the likelihood. The data vector and covariance matrix are taken from the DESI DR2 BAO products distributed with the Cobaya framework.\\

For a spatially flat background, the transverse comoving distance, the radial Hubble distance and the angle-averaged distance are

\begin{equation}
\begin{aligned}
D_M(z) &= c\int_0^z\frac{\mathrm{d}z'}{H(z')}, \\[6pt]
D_H(z) &= \frac{c}{H(z)}, \\[6pt]
D_V(z) &= \left[zD_M^2(z)D_H(z)\right]^{1/3}.
\end{aligned}
\end{equation}

The model enters through
\begin{equation}
\begin{aligned}
H(z) &= H_0
\sqrt{
\frac{\Omega_{m0}(1+z)^3}
{1-\Omega_{\rm DE}(z)}
}.
\end{aligned}
\end{equation}

where $\Omega_{\rm DE}(z)$ is obtained by integrating the ODE
\begin{equation}
\begin{aligned}
\frac{\mathrm{d}\Omega_{\rm DE}}{\mathrm{d}z}
&= \frac{
3w\Omega_{\rm DE}(1-\Omega_{\rm DE})
}{1+z}, \\[6pt]
\Omega_{\rm DE}(0) &= 1-\Omega_{m0}.
\end{aligned}
\end{equation}

with $w=-1+\epsilon\left[\Omega_c-\left(1-\Omega_{\rm DE}\right)\right]$. Since $H(z)$ has no closed form, the ODE is integrated numerically for every point of the MCMC parameter space. $D_M(z)$ is then obtained by numerical integration of $1/H(z)$ on a fine redshift grid, and $D_H(z)$ and $D_V(z)$ follow from the same reconstructed $H(z)$. Parameter sets for which the integration fails, or for which $1-\Omega_{\rm DE}\le0$ or $E^2\le0$, are assigned zero likelihood. This ensures that one numerically reconstructed expansion history is used consistently in all BAO observables.\\

In this analysis the sound horizon is treated as a free nuisance parameter, so the sampled parameters are
\begin{equation}
    \boldsymbol{\theta}=\left\{H_0,\Omega_{m0},\epsilon,\Omega_c,r_d\right\}.
\end{equation}

The BAO likelihood uses the full covariance matrix instead of treating the 13 measurements as independent. With the residual vector $\Delta\mathbf{D}=\mathbf{D}_{\rm th}-\mathbf{D}_{\rm obs}$,
\begin{equation}
    \chi^2_{\rm BAO}=\Delta\mathbf{D}^{\,T}C_{\rm BAO}^{-1}\Delta\mathbf{D},
    \qquad
    \ln\mathcal{L}_{\rm BAO}=-\frac{1}{2}\chi^2_{\rm BAO},
\end{equation}
where $C_{\rm BAO}$ is the full $13\times13$ covariance matrix. This accounts for the correlations among the DESI DR2 BAO observables.\\

\begin{figure}[htbp]
\centering
\includegraphics[width=0.68\linewidth]{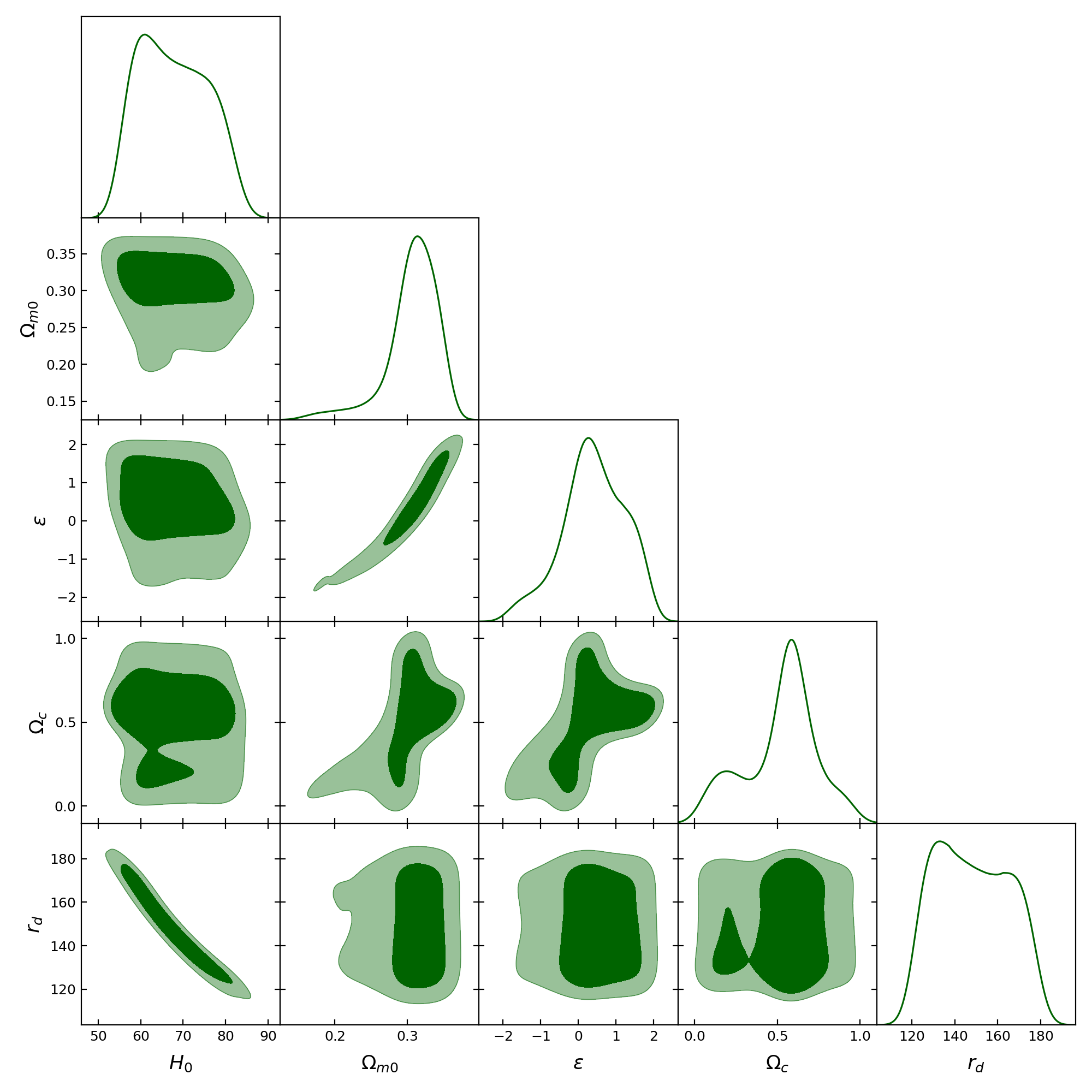}
\caption{Corner plot showing the 1D marginalized posterior distributions and 2D joint confidence regions (\(1\sigma\) and \(2\sigma\)) for the parameters \(H_0\), \(\Omega_{m0}\), \(\epsilon\), \(\Omega_c\), and \(r_d\) of the ODE model, constrained by the Baryon Acoustic Oscillations (BAO) dataset.}
    \label{fig:BAO_corner}
\end{figure}

The posterior distributions from the DESI DR2 BAO data alone are shown in Fig.~\ref{fig:BAO_corner}. Dark and light shaded regions show the 68\% and 95\% credible regions, respectively.\\

The marginalised posterior distributions indicate that the DESI DR2 BAO data provide a relatively strong constraint on the present-day matter density parameter $\Omega_{m0}$, with the distribution exhibiting a well-defined peak around $\Omega_{m0}\simeq0.31$. In contrast, the posterior distribution of $H_0$ is considerably broader, reflecting the degeneracy between the Hubble constant and the sound horizon $r_d$. Since the BAO observables are measured in units of the sound horizon, allowing $r_d$ to vary freely introduces an additional degeneracy in the inferred expansion scale. This is clearly reflected in the strong anticorrelation between $H_0$ and $r_d$ in the two-dimensional posterior distribution. The parameters $\epsilon$ and $\Omega_c$ remain comparatively weakly constrained by the BAO data alone. Their marginalised distributions extend over a substantial fraction of their respective prior ranges, indicating that the BAO measurements do not independently provide strong constraints on the detailed evolution of the dark-energy equation of state in the $\Omega_{\rm DE}$ ODE model. The posterior distribution of $\epsilon$ includes the value $\epsilon=0$, corresponding to the $\Lambda$CDM limit of the model, within its 68\% credible interval. The two-dimensional distributions also reveal degeneracies among the dark-energy parameters and $\Omega_{m0}$, suggesting that different combinations of these parameters can produce similar distance-redshift relations over the redshift range probed by the BAO observations.\\

Overall, the DESI DR2 BAO data provide useful constraints on the background expansion history, particularly through the matter density and the combination of cosmological distances with the sound horizon. However, when considered independently, they do not provide sufficient information to tightly constrain all the parameters of the $\Omega_{\rm DE}$ ODE model. The broad posterior distributions and parameter degeneracies motivate the inclusion of complementary cosmological probes, such as cosmic chronometer and supernova data, in the combined analysis. The resulting joint constraints are expected to help break these degeneracies and provide a more comprehensive assessment of the observational viability of the model.

\subsection{Union3.1 Supernova Data}
\label{subsec:Union3}

Type-Ia supernovae (SNe Ia) probe the late-time expansion history through their luminosity distances. In this work, we use the compressed Union3 distance-modulus product, \texttt{mu\_mat\_union3.1\_UNITY1.8\_template\_cosmo=2\_0\_mu.fits}, an update of the Union3 compilation \cite{Rubin:2023jdq,Hoyt:2026fve,Rubin:2026qdt}, from the Union3 release repository. The product provides 22 binned distance-modulus measurements $\mu_{\rm obs}(z_i)$ over the redshift range $0.05\le z\le2.262$, together with the inverse of the full covariance matrix, which includes statistical and systematic contributions. The full inverse covariance matrix is used in the likelihood, so the correlations among the bins are retained.\\

For a spatially flat background, the luminosity distance and the theoretical distance modulus are
\begin{align}
    D_L(z)        &= (1+z)\,\frac{c}{H_0}\int_0^z\frac{\mathrm{d}z'}{E(z')}, \\
    \mu_{\rm th}(z) &= 5\log_{10}\!\left[\frac{D_L(z)}{\mathrm{Mpc}}\right]+25
\end{align}
with
\begin{equation}
    E^2(z)=\frac{\Omega_{m0}(1+z)^3}{1-\Omega_{\rm DE}(z)},
\end{equation}
where $\Omega_{\rm DE}(z)$ is obtained by integrating
\begin{equation}
    \frac{\mathrm{d}\Omega_{\rm DE}}{\mathrm{d}z}=\frac{3\,w\,\Omega_{\rm DE}\left(1-\Omega_{\rm DE}\right)}{1+z},
    \qquad \Omega_{\rm DE}(0)=1-\Omega_{m0},
\end{equation}

with $w=-1+\epsilon\left[\Omega_c-\left(1-\Omega_{\rm DE}\right)\right]$. For every point of the MCMC parameter space the ODE is solved numerically, and the comoving distance is computed as a cumulative integral of $1/E(z)$ on a dense redshift grid. The same ODE-based expansion history is therefore used in the CC, BAO and SN likelihoods.\\

We introduce an additive offset $M$ that is common to all bins,
\begin{equation}
    \boldsymbol{\mu}_{\rm model}=\boldsymbol{\mu}_{\rm th}+M\,\mathbf{1},
\end{equation}
where $\mathbf{1}$ is a vector of ones. With the residual vector $\Delta\boldsymbol{\mu}=\boldsymbol{\mu}_{\rm model}-\boldsymbol{\mu}_{\rm obs}$, the chi-square and likelihood are
\begin{equation}
    \chi^2_{\rm SN}=\Delta\boldsymbol{\mu}^{T}C_{\rm SN}^{-1}\Delta\boldsymbol{\mu},
    \qquad
    \ln\mathcal{L}_{\rm SN}=-\frac{1}{2}\chi^2_{\rm SN},
\end{equation}
where $C_{\rm SN}$ is the covariance matrix. The sampled parameters are
\begin{equation}
    \boldsymbol{\theta}=\left\{H_0,\Omega_{m0},\epsilon,\Omega_c,M\right\},
\end{equation}

\begin{figure}[htbp]
\centering
\includegraphics[width=0.68\linewidth]{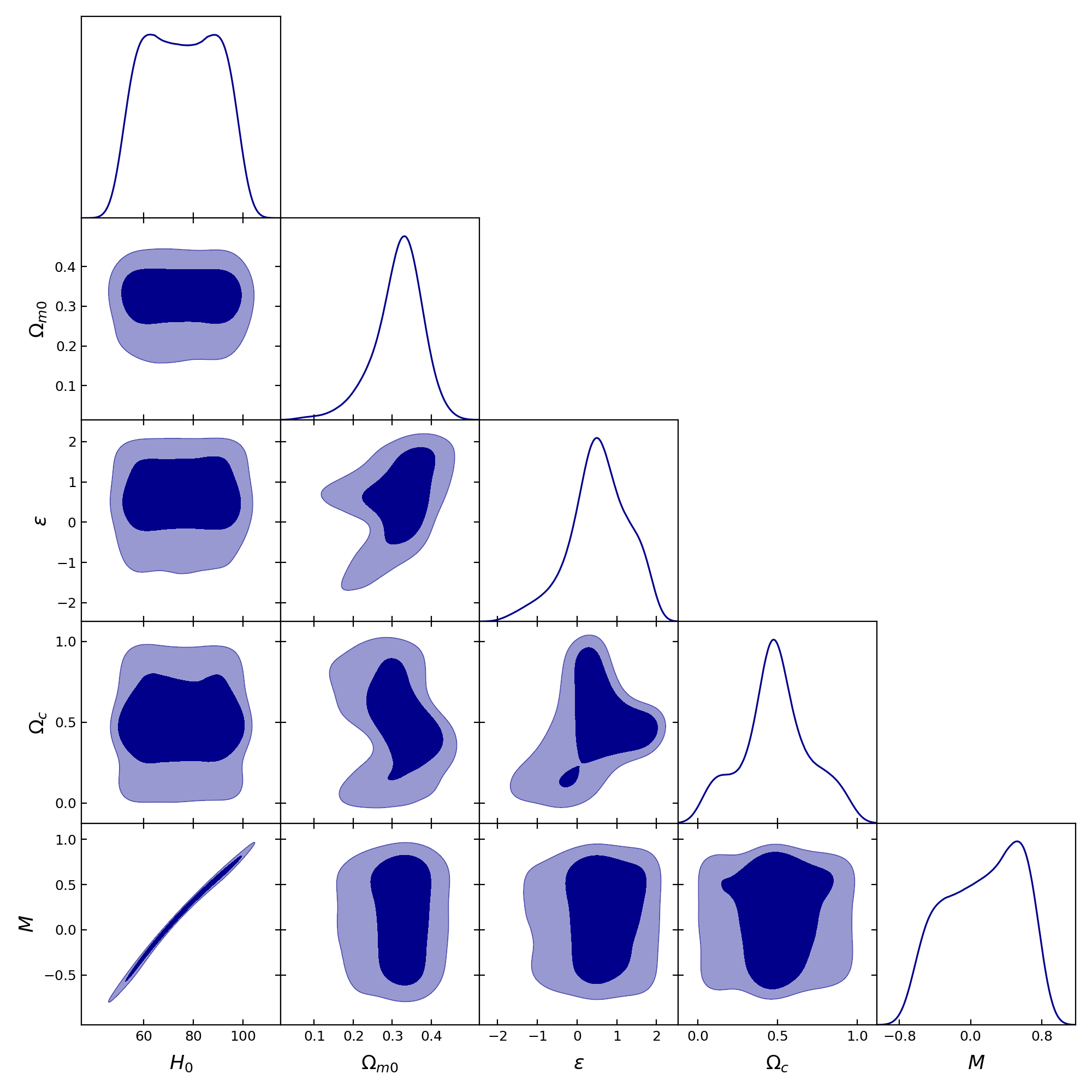}
\caption{Corner plot showing the 1D marginalized posterior distributions and 2D joint confidence regions (\(1\sigma\) and \(2\sigma\)) for the parameters \(H_0\), \(\Omega_{m0}\), \(\epsilon\), \(\Omega_c\), and \(M\) of the ODE model, constrained by the Union3.1 dataset.}
    \label{fig:Union3_corner}
\end{figure}

The posterior distributions from the Union3.1 data alone are shown in Fig.~\ref{fig:Union3_corner}. Dark and light shaded regions show the 68\% and 95\% credible regions, respectively. The marginalised posterior distributions obtained from the Union3.1 supernova data reveal a pronounced degeneracy between the Hubble constant $H_0$ and the additive magnitude offset $M$. This correlation arises because the luminosity distance depends explicitly on $H_0$, while the offset $M$ enters the theoretical distance modulus as an additive contribution. Consequently, different combinations of $H_0$ and $M$ can produce nearly identical predictions for the observed distance moduli. As a result, the supernova data alone provide only a weak constraint on $H_0$ when $M$ is allowed to vary freely. The present-day matter density parameter $\Omega_{m0}$, however, exhibits a comparatively well-defined posterior distribution, indicating that the shape of the distance-redshift relation provides useful information about the matter content of the Universe.\\

The posterior distributions of the dark-energy parameters $\epsilon$ and $\Omega_c$ are comparatively broad, reflecting the limited ability of the supernova data alone to constrain the detailed evolution of the equation of state. Although the marginalised distribution of $\epsilon$ exhibits a preference for positive values, its 68\% credible interval includes $\epsilon=0$, corresponding to the $\Lambda$CDM limit of the $\Omega_{\rm DE}$ ODE model. Therefore, the Union3.1 data alone do not provide statistically significant evidence for a departure from the cosmological constant scenario. The posterior distributions also indicate correlations among the dark-energy parameters and $\Omega_{m0}$, demonstrating that different parameter combinations can yield similar luminosity-distance histories over the redshift range covered by the supernova observations.\\

Overall, the Union3.1 supernova data provide valuable constraints on the late-time expansion history through the luminosity-distance relation. Nevertheless, the strong $H_0$--$M$ degeneracy and the broad posterior distributions of the dark-energy parameters limit the constraining power of this dataset when considered independently. These results highlight the importance of combining supernova observations with complementary probes, particularly cosmic chronometer and BAO measurements, to break parameter degeneracies and obtain tighter constraints on the $\Omega_{\rm DE}$ ODE model.

\subsection{Combined Analysis}
\label{subsec:combined}

\begin{figure}[htbp]
\centering
\includegraphics[width=0.68\linewidth]{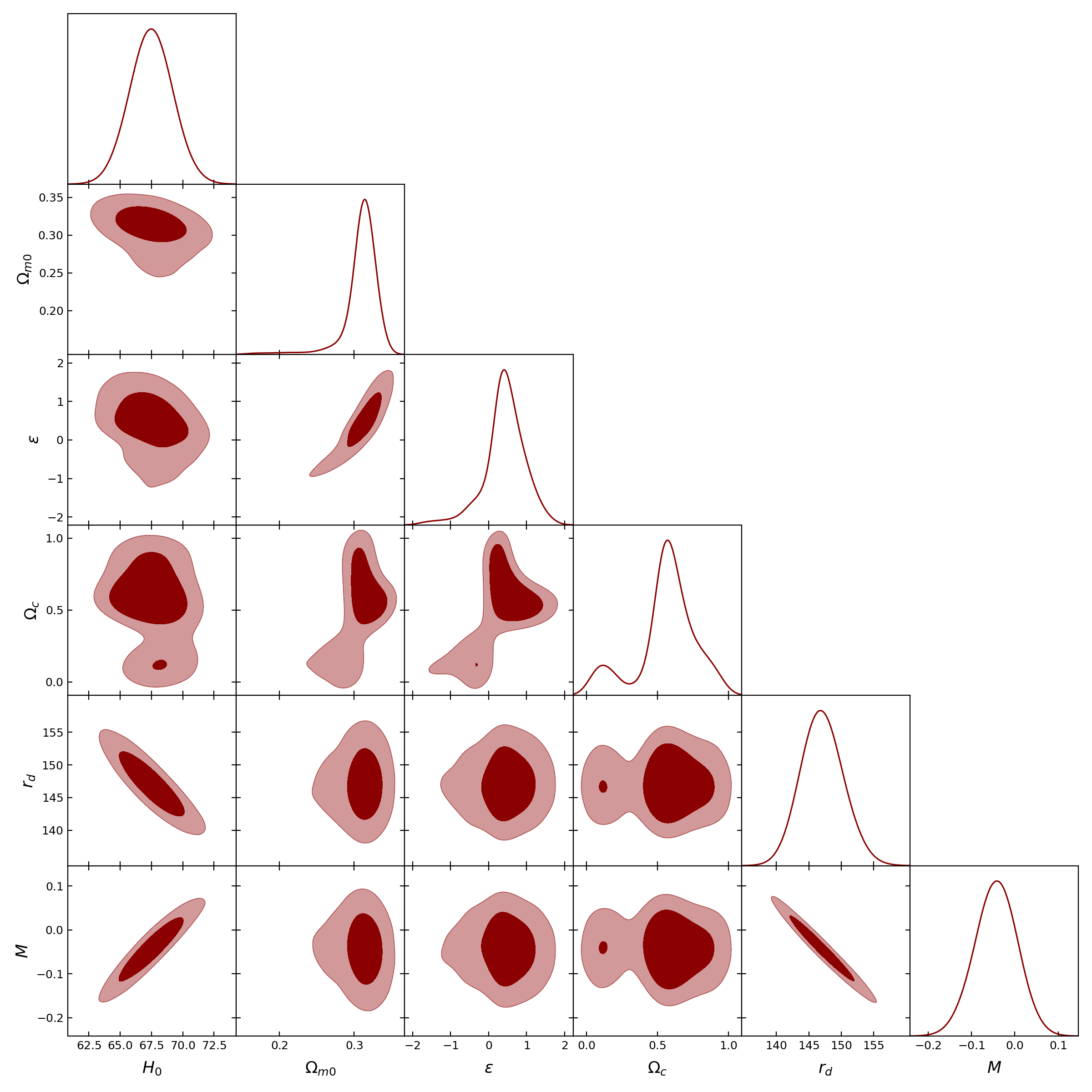}
\caption{Marginalised posterior distributions of the ODE model parameters $H_0$, $\Omega_{m0}$, $\epsilon$, $\Omega_c$, $r_d$ and $M$. The diagonal panels show the one-dimensional marginal posteriors, and the off-diagonal panels show the two-dimensional marginals with the 68\% (dark) and 95\% (light) credible contours. $H_0$ is in km\,s$^{-1}$\,Mpc$^{-1}$ and $r_d$ is in Mpc. The posteriors of $H_0$, $r_d$ and $M$ are strongly correlated, while $\Omega_{m0}$ and $\epsilon$ are positively correlated. The $\Omega_c$ posterior is bimodal, with a dominant mode near $\Omega_c\simeq0.6$ and a minor one near $0.1$.}
    \label{fig:Combined_corner}
\end{figure}

The joint constraints from the Cosmic Chronometer (CC), Union3.1 supernova and DESI DR2 BAO data are shown in Fig.~\ref{fig:Combined_corner}. In the combined analysis the four model parameters $(H_0,\Omega_{m0},\epsilon,\Omega_c)$ and the two nuisance parameters $(r_d,M)$ are constrained simultaneously. For every MCMC sample the ODE for $\Omega_{\rm DE}(z)$ is integrated numerically to obtain $E(z)$, and this expansion history is used consistently in the CC, Union3.1 and BAO likelihoods. Assuming the three datasets are statistically independent, the total chi-square and log-likelihood are
\begin{align}
    \chi^2_{\rm tot}      &= \chi^2_{\rm CC}+\chi^2_{\rm Union3.1}+\chi^2_{\rm BAO}, \\
    \ln\mathcal{L}_{\rm tot} &= \ln\mathcal{L}_{\rm CC}+\ln\mathcal{L}_{\rm Union3.1}+\ln\mathcal{L}_{\rm BAO}.\label{eq:joint_likelihood}
\end{align}
and the posterior is sampled according to
\begin{align}
    \ln\mathcal{P}(\boldsymbol{\theta}\mid\mathcal{D})=\ln\mathcal{L}_{\rm tot}+\ln\Pi(\boldsymbol{\theta}),\\
    \boldsymbol{\theta}=(H_0,\Omega_{m0},\epsilon,\Omega_c,r_d,M),
\end{align}
where $\mathcal{D}$ is the combined data set and $\Pi(\boldsymbol{\theta})$ is the prior.\\

 Combining these complementary observations helps break these degeneracies and significantly improves the precision of the inferred cosmological parameters. The resulting constraints are presented in Tables~\ref{tab:ode_constraints} and~\ref{tab:standard_model_constraints}.\\

\begin{figure}[htbp]
\centering
\includegraphics[width=0.68\linewidth]{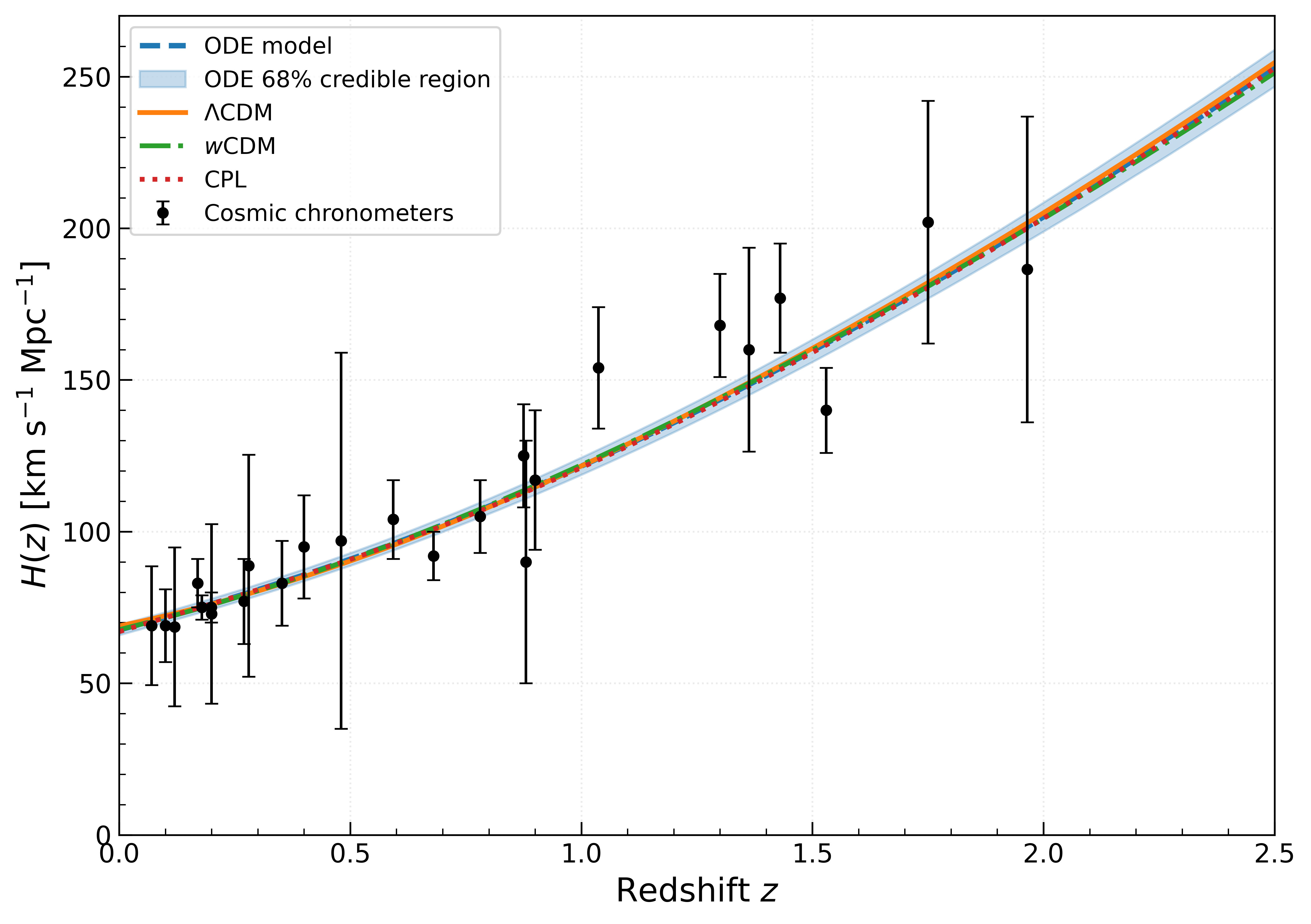}
\caption{Hubble parameter $H(z)$ as a function of redshift for the ODE model, $\Lambda$CDM, $w$CDM and CPL, compared with cosmic chronometer measurements (black points with $1\sigma$ error bars). The ODE model is shown as its median (blue dashed line) with the 68\% credible region (blue band). $\Lambda$CDM (orange solid), $w$CDM (green dash-dotted) and CPL (red dotted) are the best-fit curves. All four models are nearly indistinguishable over $0\le z\le2.5$ and lie within the scatter of the data.}
    \label{fig:Combined_Hz}
\end{figure}

The reconstructed expansion history is shown in Fig.~\ref{fig:Combined_Hz}, where the ODE model is compared with $\Lambda$CDM, $w$CDM and CPL, together with the observed CC measurements. The best-fit ODE trajectory follows the observed expansion history closely, and its $68\%$ credible region remains consistent with the CC measurements over the redshift range considered. The constrained parameters are also consistent with the values expected for a viable late-time cosmological model. These results demonstrate that the ODE model provides a satisfactory description of the expansion history when constrained using multiple independent cosmological probes.\\

To assess the relative performance of the models, we employ the Akaike Information Criterion (AIC) and Bayesian Information Criterion (BIC), with the results summarized in Table~\ref{tab:model_comparison}. The ODE model yields a lower AIC than $\Lambda$CDM, with $\Delta\mathrm{AIC}=-2.005$, indicating a modest improvement in the fit after accounting for the number of free parameters. However, the corresponding $\Delta\mathrm{BIC}=2.343$ slightly favours $\Lambda$CDM. The AIC and BIC differences between the ODE model and the CPL model are very small, indicating comparable statistical performance, while the $w$CDM model is marginally favoured by both criteria. Overall, the combined observational constraints establish the viability of the $\Omega_{\rm DE}$ ODE model and demonstrate that it can reproduce the observed expansion history with a fit comparable to the standard dark-energy parametrizations.

\begin{figure}[htbp]
\centering
\includegraphics[width=0.68\linewidth]{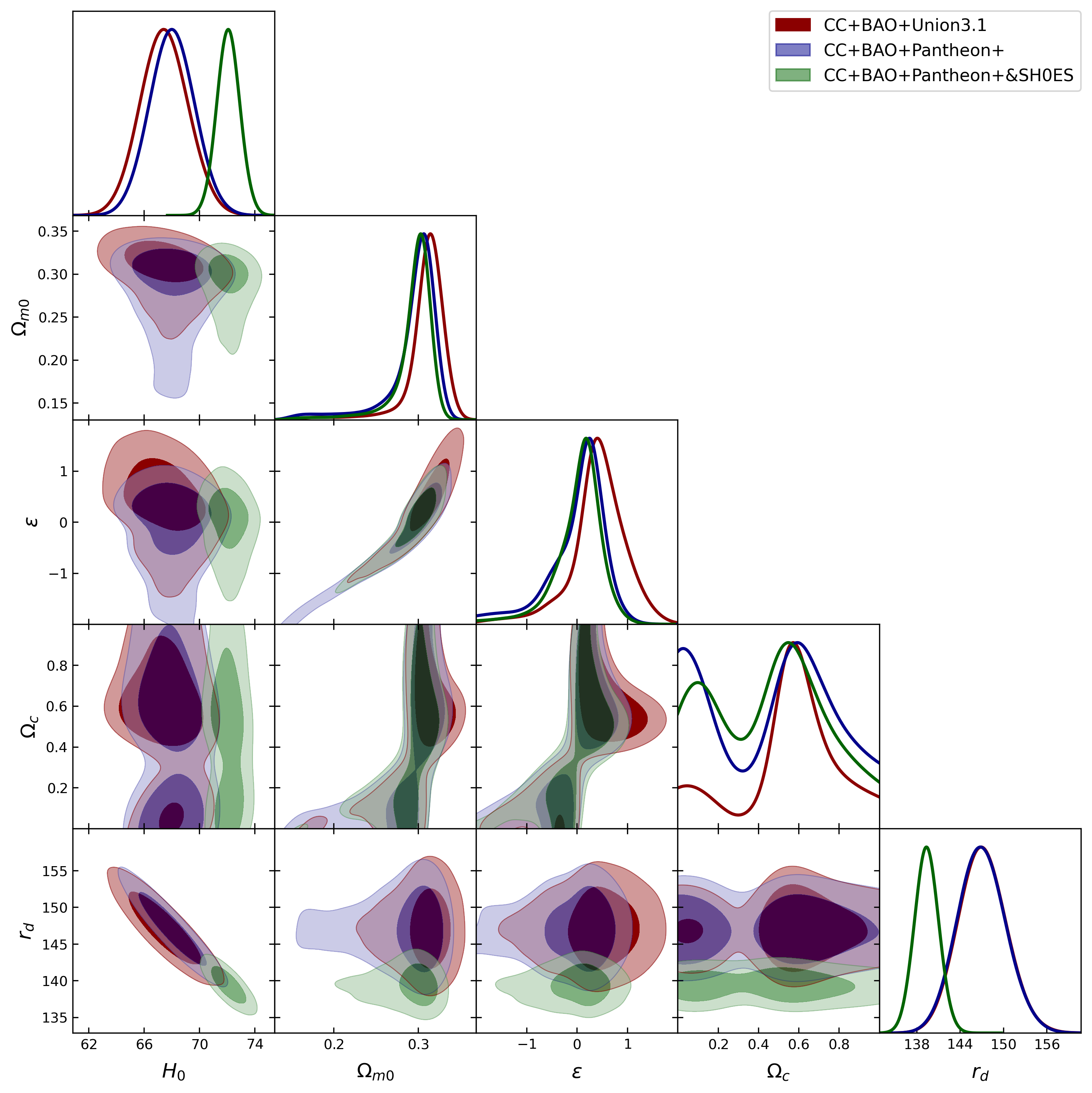}
\caption{Marginalised posterior distributions of the ODE model parameters $H_0$, $\Omega_{m0}$, $\epsilon$, $\Omega_c$ and $r_d$ for 3 combination of datasets. The diagonal panels show the one-dimensional marginal posteriors, and the off-diagonal panels show the two-dimensional marginals with the 68\% (dark) and 95\% (light) credible contours. $H_0$ is in km\,s$^{-1}$\,Mpc$^{-1}$ and $r_d$ is in Mpc.}
    \label{fig:three_datasets_corner}
\end{figure}

 Figure~\ref{fig:three_datasets_corner} compares the marginalised posteriors of the
density-fraction model for CC + BAO + Union3.1, CC + BAO + Pantheon+, and
CC + BAO + Pantheon+\&SH0ES. The two combinations without the Cepheid calibration
give mutually consistent results, with
$H_0=67.48^{+1.72}_{-1.71}$ and
$67.99^{+1.65}_{-1.64}\,{\rm km\,s^{-1}\,Mpc^{-1}}$, and
$r_d=146.98^{+3.40}_{-3.22}$ and $146.9^{+3.4}_{-3.3}$~Mpc, for Union3.1 and
Pantheon+, respectively. Including SH0ES shifts the constraints to
$H_0=72.11^{+0.85}_{-0.87}\,{\rm km\,s^{-1}\,Mpc^{-1}}$ and
$r_d=139.4^{+1.8}_{-1.7}$~Mpc. This shift follows the anticorrelation between
$H_0$ and $r_d$: BAO measurements mainly constrain the product $H_0r_d$, so a
higher value of $H_0$ requires a smaller sound horizon. The constraints on
$\Omega_{m0}$, $\epsilon$ and $\Omega_c$ change much less. A positive
correlation between $\Omega_{m0}$ and $\epsilon$ is present in all three
cases. The posterior of $\Omega_c$ is broad and bimodal, with the secondary
low-$\Omega_c$ mode more prominent for the Pantheon+ combinations. The
$\Lambda$CDM limit, $\epsilon=0$, lies within the 68\% credible interval for
both Pantheon+ combinations and near its lower edge for Union3.1. The data
therefore do not establish a significant departure from a cosmological
constant. We also note that the higher $H_0$ obtained with SH0ES should not be
read as a resolution of the Hubble tension. Before the calibration is added,
the Pantheon+ value of $H_0$ differs from the SH0ES measurement by about
$2.6\sigma$, and including it transfers the discrepancy to $r_d$, which then
lies about $4.4\sigma$ below the Planck $\Lambda$CDM value.

Tables~\ref{tab:params_all} and~\ref{tab:stats_all} compare the $\Omega_{\rm DE}$
model with $\Lambda$CDM for the three data combinations. In all cases the model
improves the minimum chi-square, by $\Delta\chi^2_{\rm min}=-6.0$, $-4.8$ and
$-3.1$ for Union3.1, Pantheon+ and Pantheon+\&SH0ES, respectively. The gain comes
mainly from the supernova and BAO terms ($\Delta\chi^2_{\rm SN}=-3.6$ and
$\Delta\chi^2_{\rm BAO}=-2.8$ for Union3.1), while the cosmic-chronometer term
changes by less than 1.2 in every case. The improvement is largest for Union3.1
and decreases when Pantheon+ and then the SH0ES calibration are used.
After accounting for the two additional parameters, the preference is weak.
For Union3.1, $\Delta{\rm AIC}=-2.0$ but $\Delta{\rm BIC}=+2.3$ \cite{Liddle:2007fy}. For Pantheon+,
$\Delta{\rm AIC}=-0.8$ and the BIC penalises the model by $\Delta{\rm BIC}=+10.0$,
because $\ln N$ is larger for the bigger sample. With SH0ES the AIC no longer
favours the model ($\Delta{\rm AIC}=+0.9$). Since $\Omega_c$ is unidentifiable at
$\epsilon=0$, these differences should not be converted into a significance with
a standard $\chi^2$ calibration, and the Bayesian evidence of
Sec.~\ref{sec:evidence} is the more reliable comparison.
The parameter constraints are consistent across the three combinations.
$\epsilon=0$ lies just outside the 68\% interval for Union3.1
($\epsilon=0.43^{+0.49}_{-0.38}$) but well inside it for both Pantheon+
combinations. Adding SH0ES shifts $H_0$ upward and $r_d$ downward by
nearly identical amounts in $\Lambda$CDM and in the $\Omega_{\rm DE}$ model, so
the shift is a property of the calibration and not of the dark-energy
parametrisation.




\begin{table}[t]
\centering
\caption{Parameter constraints for the proposed ODE dark-energy model.
The individual constraints are obtained from CC, DESI DR2 BAO, and
Union3.1, while the combined constraints use the joint CC + DESI DR2
BAO + Union3.1 dataset. Results are reported as median values with
68\% confidence intervals.}
\label{tab:ode_constraints}

\small
\setlength{\tabcolsep}{5pt}
\renewcommand{\arraystretch}{1.5}

\begin{tabular*}{\textwidth}
{@{\extracolsep{\fill}}lcccccc@{}}
\toprule
Dataset / Model
& $H_0$
& $\Omega_{m0}$
& $\epsilon$
& $\Omega_c$
& $r_d$
& $M$ \\
\midrule

CC
& $68.6355^{+4.6830}_{-4.2620}$
& $0.3115^{+0.0739}_{-0.0725}$
& $-0.0646^{+1.1774}_{-1.2241}$
& $0.5117^{+0.3045}_{-0.3325}$
& --
& -- \\

\addlinespace[5pt]

DESI DR2 BAO
& $67.1354^{+10.0961}_{-8.5969}$
& $0.3121^{+0.0288}_{-0.0315}$
& $0.3954^{+0.9579}_{-0.7789}$
& $0.5662^{+0.1426}_{-0.3150}$
& $147.2999^{+21.8294}_{-19.1778}$
& -- \\

\addlinespace[5pt]

Union3.1
& $75.1720^{+17.0315}_{-17.0207}$
& $0.3231^{+0.0505}_{-0.0661}$
& $0.5598^{+0.8098}_{-0.6989}$
& $0.4801^{+0.2401}_{-0.2155}$
& --
& $0.1897^{+0.4444}_{-0.5575}$ \\

\addlinespace[5pt]

Combined ODE
& $67.4826^{+1.7200}_{-1.7144}$
& $0.3131^{+0.0145}_{-0.0158}$
& $0.4330^{+0.4964}_{-0.3865}$
& $0.5689^{+0.1838}_{-0.1453}$
& $146.9753^{+3.3970}_{-3.2160}$
& $-0.0426^{+0.0483}_{-0.0497}$ \\

\bottomrule
\end{tabular*}
\end{table}


\begin{table}[t]
\centering
\caption{Parameter constraints for the $\Lambda$CDM, wCDM, and CPL
dark-energy models obtained from the combined CC + DESI DR2 BAO +
Union3.1 dataset. Results are reported as median values with
68\% confidence intervals.}
\label{tab:standard_model_constraints}

\small
\setlength{\tabcolsep}{5pt}
\renewcommand{\arraystretch}{1.5}

\begin{tabular*}{\textwidth}
{@{\extracolsep{\fill}}lcccccc@{}}
\toprule
Model
& $H_0$
& $\Omega_{m0}$
& $w_0$
& $w_a$
& $r_d$
& $M$ \\
\midrule

$\Lambda$CDM
& $68.8869^{+1.6189}_{-1.5985}$
& $0.3024^{+0.0082}_{-0.0080}$
& --
& --
& $146.8362^{+3.4232}_{-3.3087}$
& $-0.0339^{+0.0495}_{-0.0501}$ \\

\addlinespace[5pt]

wCDM
& $67.6501^{+1.6784}_{-1.6623}$
& $0.2977^{+0.0086}_{-0.0085}$
& $-0.8975^{+0.0487}_{-0.0488}$
& --
& $146.9660^{+3.4045}_{-3.2708}$
& $-0.0439^{+0.0492}_{-0.0499}$ \\

\addlinespace[5pt]

CPL
& $67.0076^{+1.7356}_{-1.7046}$
& $0.3208^{+0.0152}_{-0.0181}$
& $-0.7862^{+0.1018}_{-0.0968}$
& $-0.7176^{+0.5403}_{-0.5310}$
& $147.1081^{+3.4069}_{-3.2705}$
& $-0.0451^{+0.0490}_{-0.0499}$ \\

\bottomrule
\end{tabular*}
\end{table}


\begin{table}[htbp]
\centering
\caption{Best-fit statistics and information criteria for the
$\Lambda$CDM, $w$CDM, CPL, and proposed ODE dark-energy models
using the combined CC, DESI DR2 BAO, and Union3.1 datasets.
The quantities $\Delta\mathrm{AIC}$ and $\Delta\mathrm{BIC}$
are calculated relative to the $\Lambda$CDM model.\\}
\label{tab:model_comparison}
\begin{tabular}{lccccccc}
\hline
Model
& $N_{\rm par}$
& $\chi^2_{\min}$
& $\chi^2_{\min}/\mathrm{dof}$
& AIC
& BIC
& $\Delta$AIC
& $\Delta$BIC \\
\hline
$\Lambda$CDM
& 4
& 55.685
& 0.913
& 63.685
& 72.383
& 0.000
& 0.000 \\

$w$CDM
& 5
& 51.486
& 0.858
& 61.486
& 72.358
& $-2.199$
& $-0.025$ \\

CPL
& 6
& 49.632
& 0.841
& 61.632
& 74.679
& $-2.053$
& $+2.296$ \\

ODE
& 6
& 49.680
& 0.842
& 61.680
& 74.726
& $-2.005$
& $+2.344$ \\
\hline
\end{tabular}
\end{table}

\begin{table}[t]
\centering
\caption{Parameter constraints (median and 68\% interval) for $\Lambda$CDM and the
$\Omega_{\rm DE}$ model. $H_0$ is in km\,s$^{-1}$\,Mpc$^{-1}$ and $r_d$ in Mpc.
The last column is the additive offset $M$ for Union3.1 and the absolute
magnitude $M_B$ for the Pantheon+ combinations.}
\label{tab:params_all}
\resizebox{\textwidth}{!}{%
\begin{tabular}{llcccccc}
\toprule
Data & Model & $H_0$ & $\Omega_{m0}$ & $\epsilon$ & $\Omega_c$ & $r_d$ & $M\,/\,M_B$ \\
\midrule
\multirow{2}{*}{CC+BAO+Union3.1}
 & $\Lambda$CDM & $68.91^{+1.60}_{-1.62}$ & $0.3023^{+0.0081}_{-0.0079}$ & -- & -- & $146.82^{+3.43}_{-3.27}$ & $-0.034^{+0.049}_{-0.050}$ \\
 & $\Omega_{\rm DE}$ & $67.45^{+1.74}_{-1.71}$ & $0.3130^{+0.0146}_{-0.0161}$ & $0.428^{+0.495}_{-0.383}$ & $0.571^{+0.190}_{-0.147}$ & $147.03^{+3.37}_{-3.24}$ & $-0.044^{+0.049}_{-0.050}$ \\
\midrule
\multirow{2}{*}{CC+BAO+Pantheon+}
 & $\Lambda$CDM & $68.78^{+1.60}_{-1.59}$ & $0.3046^{+0.0078}_{-0.0077}$ & -- & -- & $146.82^{+3.42}_{-3.27}$ & $-19.398^{+0.049}_{-0.051}$ \\
 & $\Omega_{\rm DE}$ & $68.02^{+1.63}_{-1.61}$ & $0.3039^{+0.0123}_{-0.0275}$ & $0.172^{+0.300}_{-0.644}$ & $0.529^{+0.245}_{-0.415}$ & $146.95^{+3.37}_{-3.24}$ & $-19.412^{+0.050}_{-0.050}$ \\
\midrule
\multirow{2}{*}{CC+BAO+Pantheon+\&SH0ES}
 & $\Lambda$CDM & $72.41^{+0.83}_{-0.82}$ & $0.3014^{+0.0075}_{-0.0073}$ & -- & -- & $139.79^{+1.71}_{-1.68}$ & $-19.287^{+0.024}_{-0.024}$ \\
 & $\Omega_{\rm DE}$ & $72.09^{+0.83}_{-0.83}$ & $0.3008^{+0.0113}_{-0.0195}$ & $0.132^{+0.287}_{-0.490}$ & $0.493^{+0.243}_{-0.353}$ & $139.38^{+1.69}_{-1.66}$ & $-19.288^{+0.024}_{-0.024}$ \\
\bottomrule
\end{tabular}}
\end{table}

\begin{table}[t]
\centering
\caption{Best-fit statistics and information criteria for $\Lambda$CDM and the
$\Omega_{\rm DE}$ model. Differences are relative to $\Lambda$CDM for the same data.}
\label{tab:stats_all}
\resizebox{\textwidth}{!}{%
\begin{tabular}{llccccccccccccc}
\toprule
Data & Model & $N$ & $k$ & $\chi^2_{\rm CC}$ & $\chi^2_{\rm BAO}$ & $\chi^2_{\rm SN}$ & $\chi^2_{\rm min}$ & $\chi^2_{\rm min}/{\rm dof}$ & AIC & BIC & $\Delta\chi^2_{\rm min}$ & $\Delta$AIC & $\Delta$BIC \\
\midrule
\multirow{2}{*}{CC+BAO+Union3.1}
 & $\Lambda$CDM & 65 & 4 & 14.59 & 10.57 & 30.52 & 55.685 & 0.913 & 63.685 & 72.383 & 0 & 0 & 0 \\
 & $\Omega_{\rm DE}$ & 65 & 6 & 14.99 & 7.74 & 26.95 & 49.680 & 0.842 & 61.680 & 74.726 & $-6.005$ & $-2.005$ & $+2.344$ \\
\midrule
\multirow{2}{*}{CC+BAO+Pantheon+}
 & $\Lambda$CDM & 1633 & 4 & 14.57 & 10.92 & 1405.22 & 1430.709 & 0.878 & 1438.709 & 1460.302 & 0 & 0 & 0 \\
 & $\Omega_{\rm DE}$ & 1633 & 6 & 14.77 & 8.60 & 1402.58 & 1425.948 & 0.876 & 1437.948 & 1470.337 & $-4.761$ & $-0.761$ & $+10.036$ \\
\midrule
\multirow{2}{*}{CC+BAO+Pantheon+\&SH0ES}
 & $\Lambda$CDM & 1700 & 4 & 19.30 & 10.46 & 1456.85 & 1486.608 & 0.877 & 1494.608 & 1516.362 & 0 & 0 & 0 \\
 & $\Omega_{\rm DE}$ & 1700 & 6 & 20.45 & 8.94 & 1454.09 & 1483.486 & 0.876 & 1495.486 & 1528.117 & $-3.122$ & $+0.878$ & $+11.755$ \\
\bottomrule
\end{tabular}}
\end{table}

\subsection{Bayesian Evidence}
\label{sec:evidence}

While the AIC and BIC assess model performance using the
maximum-likelihood value together with a penalty for model
complexity, Bayesian evidence \cite{Kass:1995loi} provides a complementary
measure by integrating the likelihood over the entire
parameter space allowed by the prior. The Bayesian evidence
for a model $\mathcal{M}$ is defined as
\begin{equation}
  \mathcal{Z}_{\mathcal{M}} =
  \int \mathcal{L}(\mathcal{D}\,|\,\boldsymbol{\theta},\mathcal{M})
  \,\pi(\boldsymbol{\theta}\,|\,\mathcal{M})\,
  d\boldsymbol{\theta},
  \label{eq:evidence}
\end{equation}
where $\mathcal{L}$ denotes the combined CC + DESI DR2 BAO
+ Union3.1 likelihood defined in Eq.~\eqref{eq:joint_likelihood},
and $\pi$ is the normalized prior probability density.
The relative support for two competing models is quantified
by the Bayes factor,
\begin{equation}
  \ln B_{ij} = \ln\mathcal{Z}_i-\ln\mathcal{Z}_j,
  \label{eq:bayesfactor}
\end{equation}
where a positive value favours model $i$ over model $j$.
We interpret the Bayes factors using the Jeffreys scale
\cite{Jeffreys1961}, following the modified classification
discussed by Trotta~\cite{Trotta:2008qt}. Specifically,
$|\ln B|<1$ indicates inconclusive evidence,
$1\leq|\ln B|<2.5$ indicates weak evidence,
$2.5\leq|\ln B|<5$ indicates moderate evidence, and
$|\ln B|\geq5$ indicates strong evidence.

\paragraph{Method.}

We calculate the Bayesian evidence using nested sampling
\cite{Skilling:2006gxv}, implemented through the
\texttt{dynesty} package~\cite{Speagle:2019ivv}.
The calculations employ 1000 live points, multi-ellipsoidal
bounding, random-slice sampling, and a stopping criterion
of $\Delta\ln\mathcal{Z}<0.1$. For consistency with the
parameter estimation analysis, we use the same observational
likelihoods, numerical integration of the background
evolution equation, and prior distributions as in the
MCMC analysis. The nuisance parameters $r_d$ and $M$ are
sampled independently as free parameters in every model.

To assess the numerical stability of the evidence estimates,
each model is evaluated using three independent random
seeds. We quote the mean of the resulting $\ln\mathcal{Z}$
values and adopt the larger of the nested-sampling error
estimate and the scatter between independent runs as the
quoted uncertainty. The Gaussian normalization constant
of the likelihood is omitted, as in the MCMC analysis.
Since this constant is common to all models considered
here, it cancels in the calculation of the Bayes factors.




\paragraph{Results.}

The Bayes factors of the ODE model relative to the
other considered models, for both baseline and narrow
prior choices, are summarized in
Table~\ref{tab:bayesfactors}.

For the baseline priors, the ODE model yields
\begin{equation}
  \ln B_{\mathrm{ODE},\Lambda\mathrm{CDM}}
  =+0.21\pm0.35,
\end{equation}
indicating inconclusive evidence relative to $\Lambda$CDM.
Although the minimum chi-square of the ODE model is lower
than that of $\Lambda$CDM by approximately six
(Table~\ref{tab:model_comparison}), this improvement in
the maximum-likelihood fit is not sufficient to produce
a decisive increase in the Bayesian evidence. The
integration over the additional parameter space associated
with $\epsilon$ and $\Omega_c$ introduces an Occam penalty,
which accounts for the fraction of the prior volume that
provides a good description of the observations. Thus,
the improved best-fit value does not translate into
substantial evidence in favour of the more complex model.

The evidence also does not favour the other dynamical
dark-energy parametrizations over $\Lambda$CDM. In
particular, we obtain
$\ln B_{\mathrm{wCDM},\Lambda\mathrm{CDM}}
=-0.96\pm0.18$ and
$\ln B_{\mathrm{CPL},\Lambda\mathrm{CDM}}
=-1.45\pm0.23$.
The former is inconclusive, whereas the latter indicates
weak evidence against CPL relative to $\Lambda$CDM.
Consequently, none of the considered extensions provides
decisive Bayesian evidence for departing from the
standard cosmological model.

We next compare the ODE model directly with the two
dynamical dark-energy parametrizations. The resulting
Bayes factors are
\begin{align}
  \ln B_{\mathrm{ODE},\mathrm{wCDM}}
  &=+1.17\pm0.35,\\
  \ln B_{\mathrm{ODE},\mathrm{CPL}}
  &=+1.66\pm0.38.
\end{align}
Both comparisons indicate weak evidence in favour of
the ODE model. In the ODE--CPL comparison, the two
models have the same number of free parameters and
produce nearly identical minimum chi-square values
(Table~\ref{tab:model_comparison}). Therefore, the
weak preference for the ODE parametrization is not
primarily associated with a substantial improvement
in the best-fit likelihood. Instead, it reflects the
relative distribution of likelihood support across
their respective prior parameter spaces.

In particular, the Bayesian evidence depends on the
adopted prior ranges and their induced probability
measures. The priors on $(\epsilon,\Omega_c)$ and
$(w_0,w_a)$ define different parameter-space regions
and need not assign the same prior weight to
observationally similar expansion histories. The
resulting Bayes factor should therefore be interpreted
in the context of the adopted prior prescriptions
rather than as an entirely prior-independent preference
for one functional form.

\paragraph{Sensitivity to prior choices.}

To examine the dependence of the evidence on the
prior ranges, we repeat the nested-sampling calculation
using narrower priors on $\epsilon$, $w_0$, and $w_a$,
while retaining the same ranges for the remaining
parameters.
With these narrower priors, the Bayes factor of the
ODE model relative to $\Lambda$CDM increases to
\begin{equation}
  \ln B_{\mathrm{ODE},\Lambda\mathrm{CDM}}
  =+0.72\pm0.18.
\end{equation}
Although this represents an increase in the relative
evidence, the comparison remains inconclusive on the
adopted Jeffreys scale. This change illustrates that
the evidence is sensitive to the prior volume assigned
to the additional model parameters.

For the comparisons with the other dynamical models,
we obtain
\begin{align}
  \ln B_{\mathrm{ODE},\mathrm{wCDM}}
  &=+1.16\pm0.24,\\
  \ln B_{\mathrm{ODE},\mathrm{CPL}}
  &=+1.33\pm0.18.
\end{align}
Both values remain within the weak-evidence category.
The ODE model therefore retains a modest preference
over $w$CDM and CPL under the alternative prior
prescription. Nevertheless, the magnitude of these
Bayes factors is insufficient to establish a decisive
statistical preference.

As an additional numerical consistency check, the
posterior distributions obtained from nested sampling
are compared with those from the MCMC analysis.
The resulting constraints on $H_0$, $\Omega_{m0}$,
$\epsilon$, $\Omega_c$, $r_d$, and $M$ are consistent
within their respective uncertainties. This agreement
supports the consistency of the likelihood and prior
implementations used in the two sampling approaches.

\paragraph{Summary.}

The Bayesian evidence indicates that the density-fraction
ODE model is statistically competitive with $\Lambda$CDM,
but the available observations do not provide decisive
evidence in its favour. The model is weakly favoured over
$w$CDM and CPL for both prior choices considered, although
the strength of this preference depends on the adopted
prior ranges.

These findings complement the AIC and BIC comparisons,
which also indicate that the differences in statistical
performance among the dynamical dark-energy models are
relatively small. However, the criteria do not produce
an identical ranking of the models: the AIC/BIC analysis
marginally favours $w$CDM, whereas the Bayesian evidence
weakly favours the ODE parametrization over $w$CDM and
CPL. Taken together, the results do not establish the
statistical superiority of the ODE model over
$\Lambda$CDM or the other considered parametrizations.
Instead, they show that it provides a competitive
description of the late-time expansion history within
the adopted observational and prior framework.

\begin{table}[htbp]
\centering
\caption{Bayes factors of the density-fraction ODE model
relative to $\Lambda$CDM, $w$CDM, and CPL for the
baseline and narrower prior choices. Positive values
favour the ODE model.}
\label{tab:bayesfactors}
\begin{tabular}{lcc}
\hline\hline
Model comparison
& Baseline priors
& Narrow priors \\
\hline
ODE vs. $\Lambda$CDM
& $+0.21 \pm 0.35$
& $+0.72 \pm 0.18$ \\

ODE vs. $w$CDM
& $+1.17 \pm 0.35$
& $+1.16 \pm 0.24$ \\

ODE vs. CPL
& $+1.66 \pm 0.38$
& $+1.33 \pm 0.18$ \\
\hline\hline
\end{tabular}
\end{table}

\subsection{Deceleration parameter}
\label{subsec:deceleration_parameter}

The deceleration parameter provides a useful diagnostic of
the expansion history of the Universe and is defined in
terms of the scale factor as
\begin{equation}
    q(z)=-\frac{\ddot{a}}{aH^2},
    \label{eq:deceleration_parameter}
\end{equation}
where $H=\dot{a}/a$ is the Hubble parameter. A negative
value of $q$ corresponds to accelerated expansion, whereas
a positive value indicates decelerated expansion. The
transition between these two regimes occurs at the
transition redshift $z_t$, defined by $q(z_t)=0$.

For a spatially flat Universe containing pressureless
matter and dark energy, the deceleration parameter can
be expressed as
\begin{equation}
    q(z)=\frac{1}{2}
    +\frac{3}{2}w(z)\Omega_{\rm DE}(z).
    \label{eq:q_ode}
\end{equation}
For the proposed density-fraction ODE model, the
equation-of-state parameter is
\begin{equation}
    w(z)=-1+\epsilon
    \left[\Omega_c-\Omega_{\rm m}(z)\right],
\end{equation}
where $\Omega_{\rm m}(z)=1-\Omega_{\rm DE}(z)$.
We obtain the evolution of $q(z)$ by evaluating
Eq.~\eqref{eq:q_ode} for the posterior samples of the
ODE model. The median of the resulting distribution
provides the central reconstruction, while the shaded
regions represent the $68\%$ and $95\%$ credible
intervals.

\begin{figure}[htbp]
    \centering
    \includegraphics[width=0.68\linewidth]{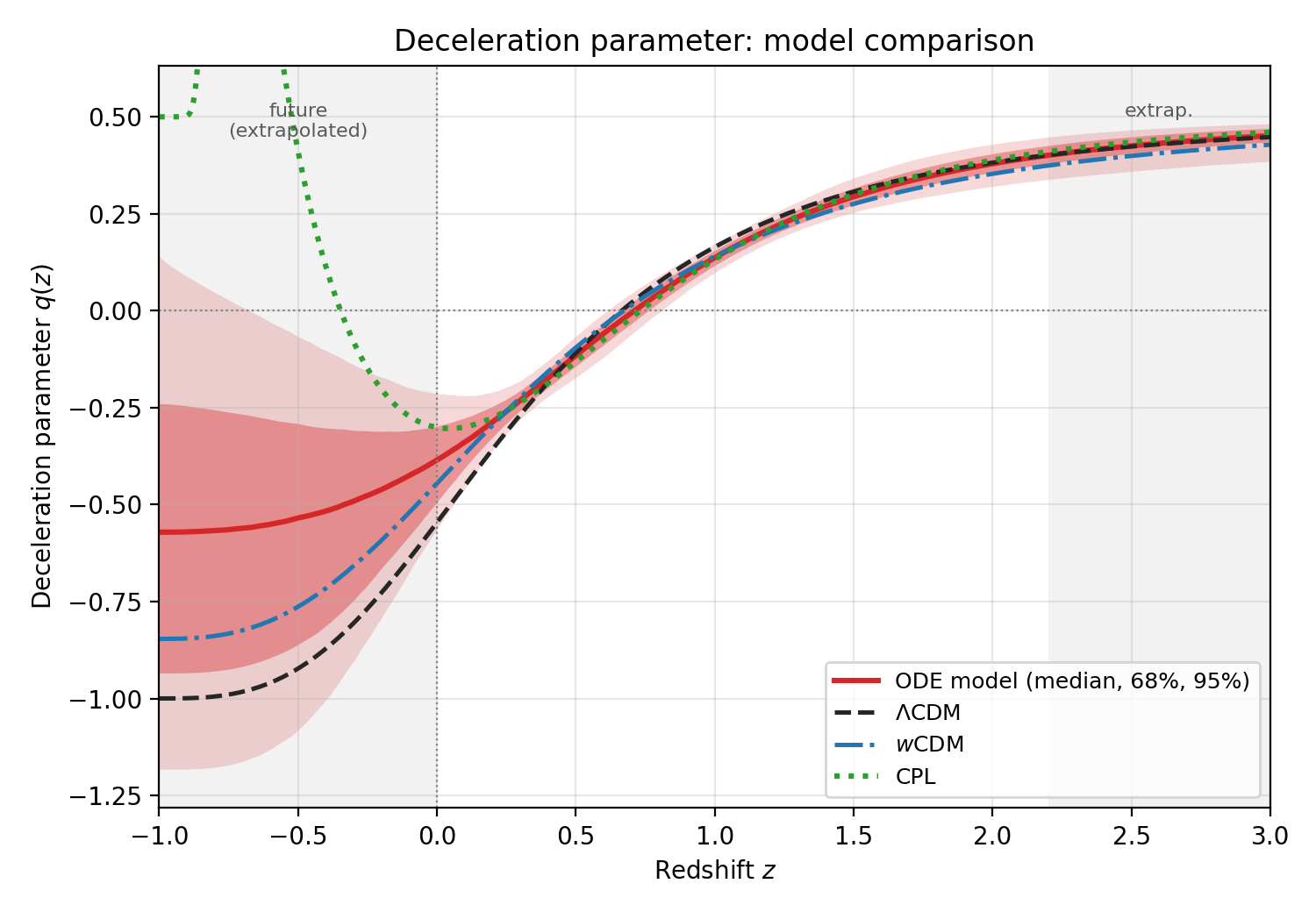}
    \caption{
    Evolution of the deceleration parameter $q(z)$ for
    the ODE model, $\Lambda$CDM, $w$CDM, and CPL.
    The solid red curve represents the posterior median
    of the ODE model, with the shaded regions indicating
    its $68\%$ and $95\%$ credible intervals.
    The other models are evaluated at their respective
    median parameter values. The horizontal dotted line
    marks $q=0$, corresponding to the transition between
    accelerated and decelerated expansion, while the
    vertical dotted line indicates the present epoch
    ($z=0$). The grey-shaded regions denote extrapolations
    beyond the observational redshift range, namely
    $z<0$ and $z>2.2$.
    }
    \label{fig:qz}
\end{figure}

Figure~\ref{fig:qz} compares the reconstructed
deceleration parameter of the ODE model with the
corresponding predictions of $\Lambda$CDM, $w$CDM,
and CPL. At the present epoch, the ODE model gives
\begin{equation}
    q_0=-0.385,
    \qquad
    q_0\in[-0.493,-0.298]
    \quad (68\%~{\rm credible~interval}).
\end{equation}
The negative value indicates that the Universe is
currently undergoing accelerated expansion. The
corresponding present-day values for $\Lambda$CDM,
$w$CDM, and CPL are $q_0=-0.546$, $-0.445$, and
$-0.301$, respectively. Thus, the present acceleration
predicted by the ODE model is weaker than that of
$\Lambda$CDM and $w$CDM, while it is comparable to
the CPL prediction.

The ODE posterior reconstruction also exhibits a
transition from decelerated expansion at earlier
epochs to accelerated expansion at late times. The
transition redshift inferred from the posterior
reconstruction is
\begin{equation}
    z_t=0.711^{+0.050}_{-0.049}.
\end{equation}
The best-fit ODE parameters give $z_t=0.741$,
consistent with the posterior estimate. For comparison,
the transition redshifts obtained for $\Lambda$CDM,
$w$CDM, and CPL are $0.665$, $0.672$, and $0.733$,
respectively. The ODE transition therefore occurs at
a slightly higher redshift than in $\Lambda$CDM and
$w$CDM, but at a lower redshift than in CPL.

At higher redshifts, the predictions of the four models
approach one another, with the deceleration parameter
tending towards the matter-dominated value
$q\simeq 1/2$. This behaviour reflects the increasing
contribution of pressureless matter to the total energy
density at earlier epochs. Although the models exhibit
some differences around the present epoch and during
the transition to accelerated expansion, their
predictions remain broadly similar over much of the
redshift range considered. The deceleration parameter
therefore provides a complementary consistency check
of the reconstructed background evolution, rather than
an independent indication of a statistically preferred
dark-energy parametrisation.

\subsection{Distinguishability from the CPL parametrization}
\label{sec:cpl_distinguish}

The local correspondence established in Sec.~\ref{sec:theory}
(Eq.~\eqref{eq:matching}) maps each posterior sample of the
$\Omega_{\rm DE}$ model onto a pair of effective CPL coefficients,
such that the two parametrizations share the same present-day
equation of state and its first redshift derivative. However, this
correspondence is local and does not guarantee that the two
descriptions remain identical at finite redshift. We therefore
investigate both the differences between their reconstructed
equation-of-state histories and the extent to which these differences
survive in the corresponding cosmological observables. This provides
a direct assessment of the distinguishability of the two functional
forms and complements the statistical model comparison discussed
in Sec.~III.

\paragraph*{Locally matched construction.}

For each of the $N_s$ posterior samples from the combined
CC+BAO+Union3.1 analysis, we retain
$(H_0,\Omega_{m0},r_d)$ and calculate the effective CPL parameters
\begin{align}
w_0^{\rm eff}
&= -1+\epsilon(\Omega_c-\Omega_{m0}),\\
w_a^{\rm eff}
&=3\epsilon w_0^{\rm eff}
\Omega_{m0}(1-\Omega_{m0}),
\end{align}
which follow from the local matching relations
in Eq.~\eqref{eq:matching}.
These expressions remain well defined in the $\Lambda$CDM limit
$\epsilon\rightarrow0$, where
$w_0^{\rm eff}=-1$ and $w_a^{\rm eff}=0$, independently of
$\Omega_c$. The corresponding CPL equation of state is
\begin{equation}
w_{\rm CPL}(z)
=
w_0^{\rm eff}
+w_a^{\rm eff}\frac{z}{1+z},
\end{equation}
whereas the $\Omega_{\rm DE}$ history,
\begin{equation}
w_{\Omega_{\rm DE}}(z)
=
-1+\epsilon[\Omega_c-\Omega_m(z)],
\end{equation}
is obtained by numerically integrating Eq.~\eqref{eq:dxdz}
for the same posterior sample. Thus, the two histories share the
same present-day equation of state and first redshift derivative,
while their subsequent evolution is determined by their respective
functional forms.

It is important to note that the resulting effective CPL samples
inherit the prior measure of the original
$(\epsilon,\Omega_c)$ parametrization. They do not constitute an
independent CPL posterior obtained using uniform priors on
$(w_0,w_a)$.

\begin{figure}[t]
  \centering
  \includegraphics[width=\textwidth]
  {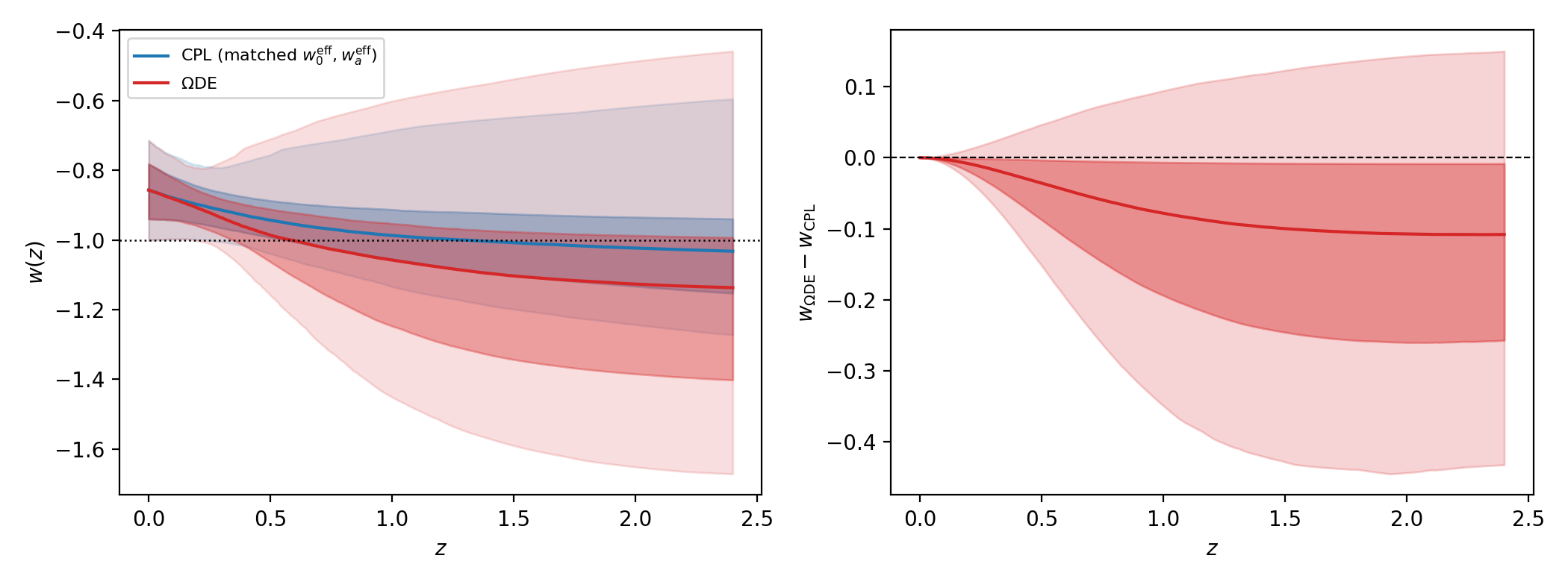}
  \caption{
  Locally matched equation-of-state histories.
  \textit{Left:} Posterior median (solid curves) with 68\% and
  95\% credible intervals for $w_{\Omega_{\rm DE}}(z)$ (red)
  and the corresponding locally matched CPL history (blue).
  \textit{Right:} The sample-by-sample difference
  $w_{\Omega_{\rm DE}}(z)-w_{\rm CPL}(z)$ with the corresponding
  credible intervals. The difference vanishes at $z=0$ with
  zero first derivative, as required by the local matching
  prescription. The horizontal dotted line marks $w=-1$.
  }
  \label{fig:matched_w}
\end{figure}

\paragraph*{Differences in the equation-of-state histories.}

Figure~\ref{fig:matched_w} compares the two locally matched
equation-of-state histories. By construction, they coincide at the
present epoch, with a median value
$w_0^{\rm eff}\simeq-0.86$. Their difference therefore begins
at quadratic order in redshift near $z=0$. Away from the present
epoch, however, the two histories gradually separate.

The CPL median evolves relatively slowly, approaching
$w\simeq-1$ near $z\simeq1.5$ and reaching approximately
$w\simeq-1.03$ at $z=2.4$. In comparison, the
$\Omega_{\rm DE}$ median decreases more rapidly, crossing
the phantom divide near $z\simeq0.6$ and reaching approximately
$w\simeq-1.14$ at $z=2.4$. Nevertheless, the pointwise 68\%
credible interval of $w_{\Omega_{\rm DE}}(z)$ includes
$w=-1$ for $z\gtrsim0.3$. Hence, the phantom-like behaviour
of the median reconstruction should not, by itself, be
interpreted as statistically significant evidence for a
phantom-divide crossing.

The difference between the two histories,
$w_{\Omega_{\rm DE}}-w_{\rm CPL}$, has a median of approximately
$-0.1$ for $z\gtrsim1.5$, where it gradually approaches a
nearly constant value. Its 68\% credible interval lies slightly
below zero for $z\gtrsim0.5$, whereas the 95\% interval
includes zero throughout the redshift range considered.
At $z=2.4$, for example, the 95\% interval extends approximately
from $-0.44$ to $+0.15$. Thus, although the median histories
exhibit a systematic offset at higher redshifts, the difference
remains comparable to the posterior uncertainty.

\paragraph*{Distinguishability at the observable level.}

A difference between two equation-of-state histories does not
necessarily imply an equally distinguishable difference in
cosmological observations. The expansion rate depends on the
integrated evolution of the dark-energy density, while cosmological
distances involve an additional integration over the expansion
history. Consequently, differences in $w(z)$ can be substantially
suppressed when propagated to the observable quantities.

To quantify this effect we use the covariance-weighted separation $S$ of
Eq.~(\ref{eq:S}), evaluated for the three CPL predictions defined in
Sec.~II\,D\,c: the locally matched CPL, $S_{\rm local}$; the CPL refitted in
$(w_0,w_a)$ at fixed $H_0$, $\Omega_{m0}$, $r_d$, $S_{\rm refit}(w_0,w_a)$; and
the CPL refitted in all five parameters, $S_{\rm refit}({\rm full})$. The
results for $384$ posterior histories are summarised in Table~\ref{tab:refit}.

The locally matched CPL gives a median $S_{\rm local}=3.4$ (68\% range
$0.65$--$15$, 95th percentile $32$), showing that the local matching
alone is not a good global approximation. Refitting only $(w_0,w_a)$
reduces the median to $0.014$ (95th percentile $0.16$, maximum $0.31$),
a reduction by a factor of $\sim 240$, and also freeing $H_0$,
$\Omega_{m0}$ and $r_d$ reduces it further to $0.0042$ (95th percentile
$0.079$, maximum $0.17$). For $97.7\%$ of the histories
$S_{\rm refit}({\rm full})<0.1$. The medians vary by less than $20\%$
between seeds ($0.0037$--$0.0043$ for the full refit). Thus, for the
present data and redshift range ($z\le2.33$), the ODE histories drawn
from the posterior can be reproduced by a CPL model with
$\Delta\chi^2\ll1$. This shows that CPL can mimic the ODE model at
current precision; it does not imply that the two models are equivalent.

\begin{table}[t]
\caption{Distribution of $S=\Delta\chi^2$ between the noiseless ODE data
vector and the CPL prediction, pooled over three seeds ($384$ posterior
draws of the CC+BAO+Union3.1 chain). Columns give the 16, 50, 84 and 95
percentiles and the maximum.}
\label{tab:refit}
\begin{ruledtabular}
\begin{tabular}{lccccc}
CPL prediction & 16\% & 50\% & 84\% & 95\% & max \\
\hline
$S_{\rm local}$                & 0.65    & 3.4    & 15     & 32    & 160 \\
$S_{\rm refit}(w_0,w_a)$       & 0.0022  & 0.014  & 0.072  & 0.16  & 0.31 \\
$S_{\rm refit}({\rm full})$    & 0.00076 & 0.0042 & 0.031  & 0.079 & 0.17 \\
\end{tabular}
\end{ruledtabular}
\end{table}

\paragraph*{Physical interpretation.}

The different high-redshift behaviour of the two equation-of-state
parametrizations can also be understood from their asymptotic
limits. As $z\rightarrow\infty$, the matter fraction approaches
unity, and the density-fraction parametrization tends towards
\begin{equation}
w_{\rm early}
=
-1+\epsilon(\Omega_c-1).
\end{equation}
In contrast, the CPL parametrization approaches
\begin{equation}
w_{\rm CPL}(z\rightarrow\infty)
=
w_0^{\rm eff}+w_a^{\rm eff}.
\end{equation}
These limiting values depend on different combinations of the
model parameters and therefore need not coincide, even when
the two histories are matched at the present epoch.

However, dark energy becomes increasingly subdominant relative
to matter at higher redshifts. Consequently, differences in
the equation of state have a reduced impact on the expansion
rate and the corresponding cosmological distances. This explains
why visible differences in the reconstructed $w(z)$ histories
can coexist with very small covariance-weighted separations
between the predicted observables.

Overall, the comparison demonstrates that the
$\Omega_{\rm DE}$ and CPL parametrizations can exhibit
different equation-of-state evolutions while remaining highly
similar at the level of the late-time background observables.
Although the locally matched histories show a systematic
separation at finite redshift, the independent CPL refitting
substantially reduces the observable-level difference.
Therefore, the current background observations provide limited
leverage for distinguishing the underlying functional forms
of these two parametrizations. This conclusion is consistent
with their nearly identical minimum $\chi^2$ values and the
absence of decisive Bayesian evidence favouring either
description.

\subsection{Reconstructed dark-energy history and crossing statistics}
\label{sec:reconstruction}

We now translate the posteriors into physical quantities: the dark-energy
equation of state $w(z)$, the density ratio
$\rho_{\rm DE}(z)/\rho_{\rm DE,0}$ and, for samples that cross $w=-1$, the
crossing redshift and the density amplitude at the extremum. We consider the
CC+BAO+Union3.1, CC+BAO+Pantheon+ and CC+BAO+Pantheon+\&SH0ES combinations.

\paragraph{Method.}
For posterior samples of $(\Omega_{m0},\epsilon,\Omega_c)$ we integrate the
background equations with $\Omega_{\rm DE}(0)=1-\Omega_{m0}$ and evaluate
$w(z)=-1+\epsilon[\Omega_c-\Omega_m(z)]$. At each redshift we compute the
posterior median and the 68\% and 95\% credible intervals. These intervals are
pointwise and do not constrain the whole history simultaneously.

\begin{figure}[t]
\centering
\includegraphics[width=\textwidth]{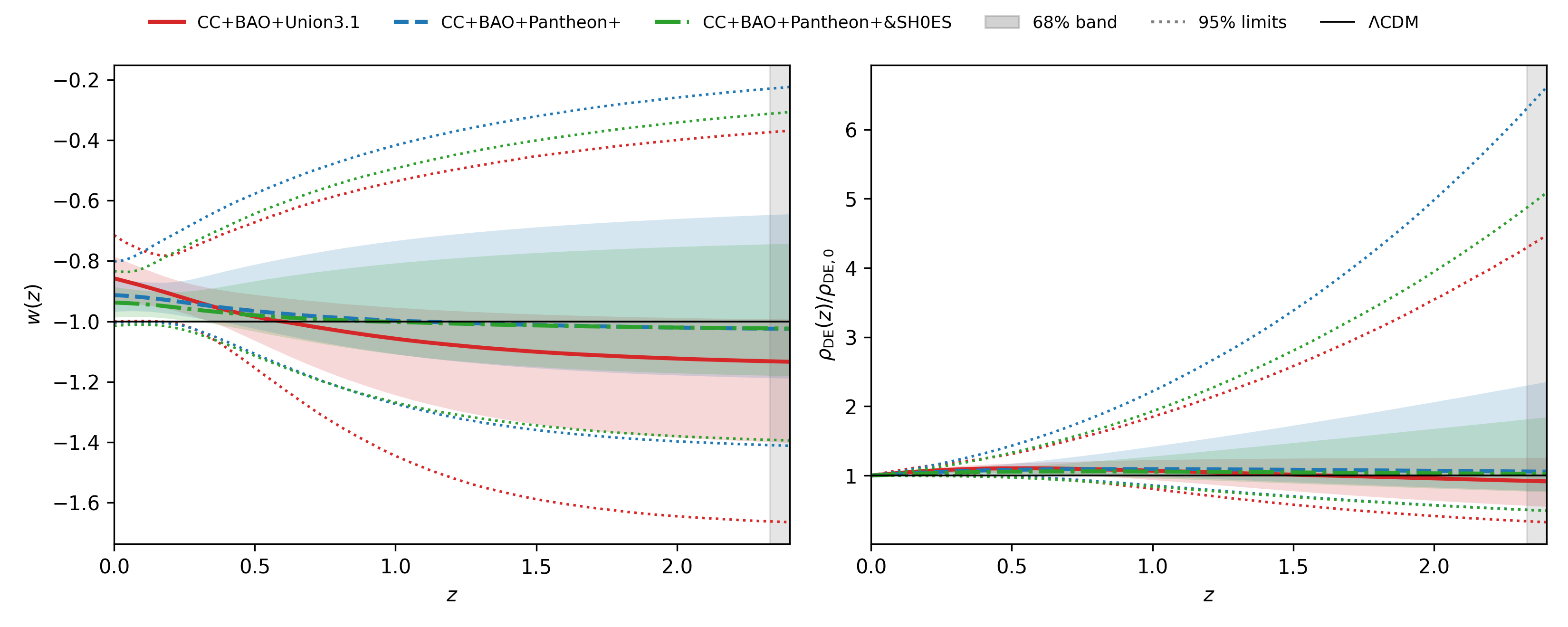}
\caption{Reconstructed equation of state $w(z)$ (left) and density ratio
$\rho_{\rm DE}(z)/\rho_{\rm DE,0}$ (right) for CC+BAO+Union3.1 (red),
CC+BAO+Pantheon+ (blue) and CC+BAO+Pantheon+\&SH0ES (green). Thick lines are
posterior medians, shaded regions the 68\% credible bands and dotted lines the
95\% limits. The black lines mark $\Lambda$CDM. The grey strip ($z>2.33$) lies
beyond the highest DESI DR2 redshift.}
\label{fig:recon_combined}
\end{figure}

\paragraph{Equation of state and density.}
Figure~\ref{fig:recon_combined} shows the reconstruction. The median
present-day values are $w_0\simeq-0.86$, $-0.91$ and $-0.94$ for the
Union3.1, Pantheon+ and Pantheon+\&SH0ES combinations, respectively. In all
three cases the median decreases with redshift and crosses $w=-1$, near
$z\simeq0.6$ for Union3.1 and $z\simeq1$ for the two Pantheon+ combinations.
At $z=2.33$ it reaches $w\simeq-1.13$ for Union3.1 but stays close to $-1.02$
for the other two. The 68\% bands exclude $w=-1$ only at low redshift,
$z\lesssim0.3$. The 95\% region widens considerably towards the past, so that
the data constrain $w(z)$ mainly at $z\lesssim1$.

The density ratio shows a mild maximum in the median, about $6$--$10\%$ above
the present value. The 68\% band lies above unity
at $z=0.5$ but includes it by $z=1$, whereas the 95\% region includes unity at
both redshifts. At high redshift the distribution is
strongly skewed: the upper 95\% limit at $z=2.33$ reaches about $4.3$, $6.3$
and $4.9$ for the three combinations. This tail comes from samples with
$\epsilon<0$, in a regime where dark energy is subdominant and weakly
constrained.

\paragraph{Crossing redshift and density extremum.}
A crossing occurs at $z_c$ satisfying $\Omega_m(z_c)=\Omega_c$. We retain the
samples with $0<z_c\le2.33$ and define
\begin{equation}
\Delta_{\rm DE}\equiv\frac{\rho_{\rm DE}(z_c)}{\rho_{\rm DE,0}}-1
=(1+z_c)^3\,\frac{\Omega_{m0}}{1-\Omega_{m0}}\,
\frac{1-\Omega_c}{\Omega_c}-1 .
\label{eq:delta_de}
\end{equation}
Samples with $\epsilon>0$ give a density maximum and those with $\epsilon<0$ a
minimum. The results are listed in Table~\ref{tab:crossing}.

\begin{table}[t]
\caption{Crossing statistics for $0<z_c\le2.33$. Fractions refer to all
posterior samples; $z_c$ and $\Delta_{\rm DE}$ are medians with 68\% intervals,
conditional on a crossing of the stated type. Components may not add to the totals in Table~\ref{tab:endpoint} because of rounding.}
\label{tab:crossing}
\renewcommand{\arraystretch}{1.35}
\begin{ruledtabular}
\begin{tabular}{llccc}
Data combination & Extremum & Fraction (\%) & $z_c$ & $\Delta_{\rm DE}$ \\
\hline
CC+BAO+Union3.1 & Maximum & 80.8 & $0.51^{+0.48}_{-0.18}$ & $0.11^{+0.07}_{-0.06}$ \\
 & Minimum & 2.0 & $0.14^{+0.38}_{-0.11}$ & $-0.003^{+0.003}_{-0.010}$ \\
CC+BAO+Pantheon+ & Maximum & 60.5 & $0.57^{+0.60}_{-0.26}$ & $0.07^{+0.06}_{-0.04}$ \\
 & Minimum & 3.0 & $0.11^{+0.39}_{-0.09}$ & $-0.002^{+0.001}_{-0.008}$ \\
CC+BAO+Pantheon+\&SH0ES & Maximum & 60.3 & $0.50^{+0.57}_{-0.24}$ & $0.05^{+0.05}_{-0.03}$ \\
 & Minimum & 5.8 & $0.14^{+0.42}_{-0.10}$ & $-0.002^{+0.002}_{-0.010}$ \\
\end{tabular}
\end{ruledtabular}
\end{table}

Most crossing samples correspond to a density maximum. The minima form a small
subset with amplitudes that cannot be distinguished from a constant density.
For the Union3.1, Pantheon+ and Pantheon+\&SH0ES combinations, respectively,
$13.6\%$, $32.9\%$ and $30.9\%$ of the samples have no crossing at positive
redshift, and $3.6\%$, $3.7\%$ and $3.0\%$ cross only beyond $z=2.33$. These fractions depend on the parametrization and on the
uniform prior on $\Omega_c$; they are not probabilities that the Universe has
crossed $w=-1$.

\paragraph{Effect of the SH0ES calibration.}
We next compare $H_0$ and $r_d$ from the Pantheon+ combinations with and
without SH0ES (Table~\ref{tab:sh0es}).

\begin{table}[t]
\caption{Constraints with and without SH0ES (median and 68\% interval). $H_0$
is in ${\rm km\,s^{-1}\,Mpc^{-1}}$ and $r_d$ in Mpc.}
\label{tab:sh0es}
\renewcommand{\arraystretch}{1.35}
\begin{ruledtabular}
\begin{tabular}{llcc}
Model & SH0ES & $H_0$ & $r_d$ \\
\hline
$\Lambda$CDM & No  & $68.8^{+1.6}_{-1.6}$ & $146.8^{+3.4}_{-3.3}$ \\
$\Lambda$CDM & Yes & $72.4^{+0.8}_{-0.8}$ & $139.8^{+1.7}_{-1.7}$ \\
$\Omega$DE   & No  & $68.0^{+1.6}_{-1.6}$ & $146.9^{+3.4}_{-3.3}$ \\
$\Omega$DE   & Yes & $72.1^{+0.8}_{-0.8}$ & $139.4^{+1.7}_{-1.6}$ \\
\end{tabular}
\end{ruledtabular}
\end{table}

Before the calibration is included, the $\Omega$DE value of $H_0$ differs from
the SH0ES result, $73.04\pm1.04~{\rm km\,s^{-1}\,Mpc^{-1}}$, by $2.6\sigma$
($2.2\sigma$ for $\Lambda$CDM). Giving the calibrator and Hubble-flow
supernovae independent magnitude offsets, with the full covariance retained,
lowers $\chi^2_{\min}$ by $8.3$ for one additional parameter ($2.9\sigma$) in
$\Omega$DE and by $6.7$ ($2.6\sigma$) in $\Lambda$CDM.

Including SH0ES raises $H_0$ and lowers $r_d$, while $H_0r_d$ changes by less
than $1\sigma$. The resulting $\Omega$DE sound horizon lies $4.5\sigma$ below
the Planck $\Lambda$CDM value, $r_d=147.09\pm0.26$~Mpc. At the best fits,
$\chi^2_{\rm CC}$ increases from $14.8$ to $20.5$, whereas
$\chi^2_{\rm BAO}$ changes only from $8.6$ to $8.9$. Adding SH0ES alone
therefore does not resolve the tension: the discrepancy is transferred to the
sound horizon and to the fit of the cosmic chronometers.

\paragraph{Interpretation.}
The posteriors shift modestly towards, but do not require, a gentle
transition from phantom-like behaviour in the past to $w>-1$ today,
accompanied by a density maximum of order 10\% or less. The feature is not significant at the 95\%
level, and for the CC+BAO+Union3.1 data the Bayesian evidence does not
significantly favour $\Omega$DE over $\Lambda$CDM. The crossing statistics should therefore be read as properties
of this parametrization's posterior, not as a detection of a phantom-divide
crossing.

\section{Conclusions}
\label{sec:conclusion}

In this work, we have investigated the observational
viability and distinguishability of a density-fraction
dark-energy parametrization, in which the equation of
state depends linearly on the evolving matter-density
parameter. Our analysis has focused on two aspects:
the extent to which this parametrization can be
distinguished from the Chevallier--Polarski--Linder
(CPL) description using late-time background
observations, and the robustness of its predicted
phantom-divide crossing under different prior
prescriptions. We have constrained the model using
cosmic chronometer measurements, DESI DR2 baryon
acoustic oscillations, and the Union3.1 supernova
compilation, treating the sound horizon as a free
parameter without imposing a cosmic microwave
background likelihood. The resulting constraints
have been compared with those obtained for
$\Lambda$CDM, $w$CDM, and CPL.

The combined observational analysis provides
constraints on the cosmological parameters of the
density-fraction model, yielding
$H_0=67.48^{+1.72}_{-1.71}\,
{\rm km\,s^{-1}\,Mpc^{-1}}$ and
$\Omega_{\rm m0}=0.3131^{+0.0145}_{-0.0158}$,
together with
$\epsilon=0.4330^{+0.4964}_{-0.3865}$ and
$\Omega_c=0.5689^{+0.1838}_{-0.1453}$.
The inferred sound horizon is
$r_{\rm d}=146.98^{+3.40}_{-3.22}\,{\rm Mpc}$.
The reconstructed expansion history is consistent
with the observed cosmic chronometer measurements
and remains broadly similar to the predictions of
the standard comparison models. The deceleration
parameter indicates a present accelerated expansion,
with $q_0=-0.385$ and a transition redshift
$z_t=0.711^{+0.050}_{-0.049}$.

The information-criterion analysis shows that the
density-fraction model provides a fit comparable
to the other considered parametrizations. In
particular, its minimum chi-square differs from
that of CPL by only approximately $0.05$, while
their AIC and BIC values are also nearly identical.
Although the density-fraction model has a modestly
lower AIC than $\Lambda$CDM, its BIC is slightly
higher. The Bayesian evidence likewise does not
establish a decisive preference over $\Lambda$CDM.
For the baseline prior choice, we obtain
$\ln B_{\rm ODE,\Lambda CDM}=+0.21\pm0.35$,
indicating inconclusive evidence. The comparisons
with $w$CDM and CPL yield weak evidence in favour
of the density-fraction model, but this preference
depends on the adopted prior ranges. Consequently,
the available observations do not establish the
statistical superiority of the density-fraction
parametrization over the standard dark-energy
descriptions.

A central result of this work concerns its
distinguishability from CPL. We constructed
sample-by-sample CPL histories by matching the
present-day equation-of-state parameter and its
first redshift derivative to those of the
density-fraction model. Although the resulting
equation-of-state histories can exhibit appreciable
differences away from the present epoch, these
differences are progressively suppressed when
propagated into the expansion rate and cosmological
distances. This behaviour follows from the
integrated dependence of the background observables
on the dark-energy equation of state.More importantly, for 384 posterior histories (three random sets of 128), the
median covariance-weighted squared separation from the locally matched CPL
history is $3.4$ (95th percentile $32$). Refitting only $(w_0,w_a)$ reduces the
median to $0.014$, and also refitting $H_0$, $\Omega_{m0}$ and $r_d$ reduces it
to $0.0042$ (95th percentile $0.079$); $97.7\%$ of the histories have
$S_{\rm refit}({\rm full})<0.1$. Hence the difference between the locally
matched histories can be absorbed by adjusting the CPL parameters, and at
present precision CPL can reproduce the density-fraction background histories.
This test is one-directional: it does not show that the density-fraction form
can reproduce arbitrary CPL histories.

We have also examined the occurrence of phantom-divide crossing within
the redshift interval $0<z_c\le2.33$. For the baseline
CC+BAO+Union3.1 analysis, 82.8\% of the posterior histories exhibit a
crossing, compared with a prior crossing fraction of 56\%. This is a
weak update ($\ln K\simeq1.3$), and it changes little across the three
endpoint priors considered ($\ln K=1.3$--$1.6$). For Pantheon+ and
Pantheon+\&SH0ES the update is inconclusive ($\ln K\lesssim0.4$).
Requiring a finite amplitude, $|1+w|>0.05$ on both sides of $-1$,
Union3.1 retains an update ($\ln K\simeq1.0$), whereas the Pantheon+
combinations show none ($\ln K\simeq-0.1$ to $-0.3$). Most crossings
correspond to a local maximum of the dark-energy density, and only a
small fraction to a local minimum. These results show that the data
shift the posterior weight modestly towards crossing histories for
Union3.1, but they do not establish a model-independent detection of
phantom-divide crossing.

The comparison between the different supernova
compilations further illustrates the sensitivity
of the inferred distance scale to the adopted
calibration. While the Union3.1 and Pantheon+
analyses without SH0ES calibration give mutually
consistent constraints on $H_0$ and $r_{\rm d}$,
including the SH0ES calibration shifts the
inferred Hubble constant upwards and the sound
horizon downwards. This behaviour reflects their
strong anticorrelation in the BAO-based distance
constraints. Since no early-Universe calibration
of the sound horizon is imposed in our baseline
analysis, the resulting shift should not be
interpreted as an independent resolution of the
Hubble tension.

Overall, our findings show that the density-fraction
dark-energy parametrization provides a viable
phenomenological description of the late-time
cosmic expansion. Its posterior shifts modestly towards crossing histories for Union3.1
($\ln K\simeq1.3$) and not significantly for Pantheon+
($\ln K\simeq0.3$--$0.4$); this update depends on the endpoint prior at
the level of $\Delta\ln K\lesssim0.3$ and is not a detection of phantom
crossing. At the same time, its background
predictions are highly degenerate with those of
CPL after allowing the latter sufficient freedom
to refit the observables. The present late-time
background data therefore provide limited
discriminatory power between these two
parametrizations.

Several extensions could help investigate these
questions further. Incorporating additional
observational probes, particularly cosmic microwave
background measurements \cite{Planck:2018vyg,Tristram:2023haj,Rosenberg:2022sdy,Planck:2015bue}, redshift-space
distortions, and weak-lensing observations \cite{DES:2021wwk,KiDS:2020ghu,Euclid:2024yrr,EUCLID:2011zbd}, would
provide complementary information about the
cosmological expansion and structure formation.
Furthermore, extending the analysis to cosmological
perturbations and the growth of large-scale
structure would be necessary to examine the
physical consistency of the parametrization beyond
the homogeneous background. Such investigations
could determine whether the density-fraction
dependence represents a distinguishable feature
of dark-energy dynamics or an effective
phenomenological description of the currently
available cosmological observations.

\end{document}